\documentclass[%
 reprint,
 amsmath,amssymb,
 aps,
 pra,
 floatfix,
]{revtex4-2}

\usepackage{amsmath}
\usepackage{amssymb}
\usepackage{mathtools}
\usepackage{stmaryrd} 
\usepackage{braket}
\usepackage{multirow}
\usepackage{booktabs}
\usepackage{color}
\usepackage{rotating}
\usepackage[T1]{fontenc}

\newcommand{\twoion}{$[\,\circ\,\bullet\,]$}
\newcommand{\threecsion}{$[\,\circ\,\bullet\,\circ\,]$}

\newcommand{\threeasion}{$[\,\bullet\,\circ\,\circ\,]$}

\newcommand{\twoionREF}{$[\,\underline{\circ}\,\bullet\,]$}
\newcommand{\threecsionREF}{$[\,\underline{\circ}\,\bullet\,\underline{\circ}\,]$}
\newcommand{\threecsioninvREF}{$[\,\underline{\bullet}\,\circ\,\underline{\bullet}\,]$}
\newcommand{\threeasionREF}{$[\,\bullet\,\underline{\circ\,\circ}\,]$}
\newcommand{\threeasiontwoREF}{$[\,\circ\,\underline{\bullet\,\bullet}\,]$}

\newcommand{\mplus}{\mathchoice{\oplus}{\oplus}{\,\oplus\,}{\,\oplus\,}}

\usepackage{graphicx}
\usepackage{dcolumn}
\usepackage{bm}
\usepackage{hyperref}

\begin{document}

\title{Third-order mode coupling in heterogeneous Coulomb crystals}

\author{Sascha Agne}
 \email{sascha.agne@ptb.de}
\affiliation{%
 Physikalisch-Technische Bundesanstalt, Bundesallee 100, 38116 Braunschweig
}%

\date{\today}
\begin{abstract}
When ions of multiple species interact in electromagnetic traps they form heterogeneous Coulomb crystals, which are used in experiments ranging from optical clocks to quantum simulators. The heterogeneity not only allows for ions to take on species-specific tasks such as cooling and logic operations, but enlarges the intrinsic interaction landscape, for which a comprehensive map is yet to be drawn. Of particular interest is the third-order Coulomb interaction, which facilitates motional mode coupling, and thereby enables sympathetic cooling even of modes that cannot be directly cooled. Here we analyze and summarize the results of Coulomb mode coupling theory for two- and three-ion mass-heterogeneous crystals. Among the many couplings we find are couplings involving the COM-derived axial mode, as well as axial-axial couplings. We identify locations of resonances and calculate coupling rates.   
\end{abstract}

\maketitle


\section{\label{sec:introduction}Introduction}
Ions in electromagnetic traps can form Coulomb crystals \cite{Drewsen2015}, in which the collective, harmonic behavior of the ions constitutes a main resource for clocks \cite{Herschbach2012} and quantum computers \cite{Bruzewicz2019}. The responsible Coulomb interaction is also an intrinsic source for weak anharmonicities, leading to a number of effects, including phase transitions from linear to three-dimensional crystal \cite{Fishman2008}, mode frequency shifts \cite{Nie2009,Mcaneny2014}, and nonlinear mode coupling \cite{Marquet2003}. Anharmonicities are often unwanted. For example, so-called spectator modes cause frequency shifts in gate modes via the cross-Kerr effect, which is a typical source of decoherence \cite{Roos2008}. On the other hand, sympathetic cooling of modes that cannot be cooled otherwise becomes possible via mode coupling \cite{Kielpinski2000,Wuebbena2012}. For example, when operating the two-qubit Mølmer–Sørensen gate \cite{Sorensen1999}, heating of the employed motional mode reduces the gate fidelity \cite{Zarantello2019}, which is particularly problematic in long algorithms, where intermediate cooling is impossible. Direct laser cooling of the two logic ions is avoided during coherent operations, as the cooling laser adversely affects the stored quantum information. This is why a third ion of a different species is included to form a three-ion crystal (the laser frequency for this so-called cooling ion is far detuned from logic ion frequencies). The three-ion motional mode chosen for the Mølmer–Sørensen gate is one where the (central) cooling ion does not participate at all. While this means that the cooling ion cannot directly heat this mode, it also means that it cannot cool this mode directly. But once the mode is coupled to another mode that is cooled, indirect cooling can happen [Fig.~\ref{fig:concept}(a)]. Mode coupling is not only a concern for ion-based quantum computers, but also for optical clocks, whose accuracy is limited by motional heating \cite{Dawel2026}. There the clock ions need assistance from a cooling ion, because they lack a cooling transition. \par
Both avoidance and utilization require the ability to identify and control anharmonicities. and intrinsic nonlinear mode coupling remains an active topic, with recent work examining its implications for trapped-ion gate performance \cite{JohnsonRuzic2025}. By contrast, how mass heterogeneity reshapes the allowed couplings (including resonance conditions and coupling rates) has received less systematic attention. For example, mass heterogeneity can enable coupling and bring modes into resonance, as Figure~\ref{fig:concept}(c) illustrates. The present work takes a step toward addressing the broader question by extending the theory for linear homoionic (single species) crystals in radially isotropic traps \cite{Marquet2003} to include heteroionic (mixed species) crystals, where at least two ions have different mass or charge. For a representative class of Coulomb crystals we identify all resonances in linear crystals, and tabulate corresponding coupling rates. In this rich coupling landscape, crystal heterogeneities and asymmetries enable coupling types that are suppressed in homoionic and symmetric situations. The typical coupling rate remains in the few kHz regime, known from homoionic cases \cite{Ding2017,Ding2017b,Ding2018,Maslennikov2019}.

\section{\label{sec:theory}Nonlinear mode coupling theory}
\begin{figure*}
\centering
\includegraphics[width=\textwidth]{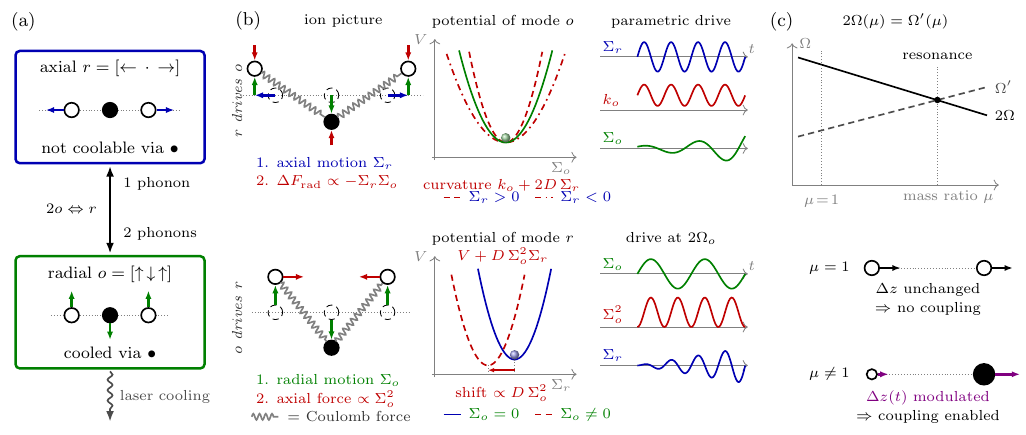}
\caption{Third-order mode coupling and the effects of mass heterogeneity. (a) Sympathetic cooling of axial mode $r=[\leftarrow\,\cdot\,\rightarrow]$ through radial mode $o=[\uparrow\,\downarrow\,\uparrow]$ via degenerate coupling $2o\Leftrightarrow r$ in the centrosymmetric crystal $[\circ\,\bullet\,\circ]$ (arrows mark ion displacements). Modes $o$ and $r$ are shown in green and blue, respectively, and their coupling in red. Since the central ion $\bullet$ is at rest in mode $r$, this mode cannot be cooled directly via $\bullet$. Instead, a phonon of $r$ is converted into two phonons of $o$, in which $\bullet$ participates, and these are removed by laser cooling of the $\bullet$ ion. (b) Physical origin of the coupling, i.e. of the third-order term $D_{oor}\Sigma_o^2\Sigma_r$ in the potential, shown in both directions. Top row ($r$ drives $o$, the direction used for cooling in (a)): an axial displacement $\Sigma_r$ (dashed circles mark the equilibrium positions) changes the ion separation and thus the Coulomb contribution to the radial confinement, giving a radial force $\Delta F_\text{rad}\propto-\Sigma_r\Sigma_o$ on the radially displaced ions. For mode $o$ the coupling term is quadratic in $\Sigma_o$, so it changes the curvature $k_o+2D_{oor}\Sigma_r$ of its potential (centre). Since $\Sigma_r$ oscillates at $\Omega_r=2\Omega_o$, the curvature $k_o$ is modulated at twice the frequency of mode $o$, which is thus driven parametrically (right). Bottom row ($o$ drives $r$): conversely, a radial displacement $\Sigma_o$ tilts the Coulomb force (springs) between neighbouring ions, which reduces the axial component of the Coulomb repulsion, so that the trap confinement is no longer balanced and pushes the outer ions inwards with a force $\propto\Sigma_o^2$. For mode $r$ the same term is linear in $\Sigma_r$ and thus shifts the potential minimum by an amount $\propto D_{oor}\Sigma_o^2$ (centre). Since $\Sigma_o^2\geq0$, the shift always has the same direction, irrespective of the sign of $\Sigma_o$. Since $\Sigma_o^2$ oscillates at $2\Omega_o$, mode $r$ is driven resonantly when $2\Omega_o=\Omega_r$ and its amplitude $\Sigma_r$ grows (right). (c) Effect of the mass ratio $\mu$ on mode frequencies (top) and mode amplitudes (bottom). As $\mu$ is tuned away from the homoionic value $\mu=1$, two axial mode frequencies $2\Omega(\mu)$ and $\Omega'(\mu)$, which do not cross for $\mu=1$, are brought into resonance. Moreover, in an in-phase motion of two equal-mass ions (e.g. homoionic $^9$Be\textemdash$^9$Be), the ion separation $\Delta z$ is unchanged, so no coupling arises. However, when the masses differ, the lighter ion oscillates with a smaller amplitude than the heavier one, so $\Delta z(t)$ is modulated and a coupling is enabled.}
\label{fig:concept}
\end{figure*}

Our goal is a Hamiltonian that captures the third-order effect of the Coulomb interaction. We build on work performed in the past for the homoionic crystals (e.g. \cite{Marquet2003,Nie2009,Mcaneny2014}), and outline the steps that lead to a generalization that includes heteroionic crystals. Hence, we consider $N>1$ ions with masses $M_m$ and charges $Q_m$, ${m=1,...,N}$, that interact via Coulomb forces in a harmonic electromagnetic trap. The trap determines the secular frequencies $\omega_{mi}$, which is the frequency ion $m$ would have along spatial axis $i$ if there were no other ions. We choose a reference species with mass $M$, charge $Q$, axial secular frequency $\omega_z$, and define relative mass ${\mu_m\coloneqq M_m/M}$ and relative charge ${\rho_m\coloneqq Q_m/Q}$ for each ion. Linear two-species crystals permit a simple symbolization that fosters visualization. We denote an ion of the reference species (for example logic ion) by $\circ$, and an ion of a co-species (for example cooling ion) by $\bullet$. To denote a linear crystal configuration (where the inter-ion axis is the $z$ axis) we use square brackets, $[\cdot\cdot\cdot]$, where $\cdot\cdot\cdot$ is a placeholder for ions. In this notation, 
\begin{itemize}
    \item[-] diionic and triionic homoionic linear crystal are $[\circ\,\circ]$ and $[\circ\,\circ\,\circ]$, respectively;
    \item[-] diionic heteroionic crystals are \twoion\, and $[\bullet\,\circ]$;
    \item[-] triionic heteroionic crystals are \threeasion, $[\circ\,\circ\,\bullet]$, and \threecsion. The first two are asymmetric, whereas the last one is centrosymmetric. 
\end{itemize}
Indices may be used for further specification. For example, $[\circ\,\bullet_\mu\,\circ]$ and $[\circ\,\bullet_\rho\,\circ]$ denote centrosymmetric crystals where the central ion differs only in mass (hence mass-heteroionic) or charge (hence charge-heteroionic) from the other ions, respectively. Each ion represents three oscillators (thus $3N$ oscillators in total), and each oscillator is uniquely identified by the composite index $mi$ ($m$ and $i$ indicate ion and spatial axis, respectively). For a more efficient treatment, we use the oscillator index, obtained according to the following scheme: 
\begin{equation}
1x\to1,...,\,Nx\to N,1y\to N+1,...,\,Nz\to3N\,.    
\end{equation}
Sums over oscillator indices (and, below, over mode indices) run from $1$ to $3N$ unless stated otherwise.
The kinetic and potential energies are given by
\begin{equation}
\begin{split}
    K(\dot{\pmb{r}})&=\frac{M}{2}\dot{\pmb{r}}^\text{T}\mathbb{M}\dot{\pmb{r}}\\
    V(\pmb{r})&=\frac{M\omega_z^2}{2}\left(\pmb{r}^\text{T}\mathbb{M}\mathbb{W}\pmb{r}+L^3\sum_{\substack{m,n=1\\m\neq n}}^N\frac{\rho_m\rho_n}{R^{(mn)}}\right)\,,
\end{split}
\end{equation} 
with position vector $\pmb{r}\coloneqq[r_1\,\cdots\,r_{3N}]^\text{T}$, distance $R^{(mn)}\coloneqq\sqrt{\sum_{i\in\{x,y,z\}}\left[r_{mi}-r_{ni}\right]^2}$ between ion $m$ and $n$, relative mass matrix $\mathbb{M}\coloneqq\text{diag}[\mu_1\,\cdots\,\mu_{3N}]$, relative frequency matrix $\mathbb{W}\coloneqq\text{diag}[\omega_1^2\,\cdots\,\omega_{3N}^2]/\omega_z^2$, as well as a characteristic length scale $L\coloneqq\left(Q^2/4\pi\epsilon_0M\omega_z^2\right)^{1/3}$. The motion we are interested in consists of small displacements from equilibrium, $\xi_m\coloneqq r_m-\bar{r}_m$, in which case we can expand the potential up to third order (neglecting the constant $V_0$) 
\begin{equation}
    V(\pmb{\xi})=\underbrace{\frac{M\omega_z^2}{2}\pmb{\xi}^\text{T}\tilde{\mathbb{B}}\pmb{\xi}}_{\mathclap{\text{harmonic potential}}}+\underbrace{\frac{M\omega_z^2}{6L}\sum_{mnp}\tilde{C}_{mnp}\xi_m\xi_n\xi_p}_{\text{anharmonic potential}}\,,
\end{equation}
where the elements of the second- and third-order ion coupling tensors, $\tilde{B}_{mn}\coloneqq\left(\frac{\partial^2 V}{\partial r_m\partial r_n}\right)_0/M\omega_z^2$ and $\tilde{C}_{mnp}\coloneqq\left(\frac{\partial^3 V}{\partial r_m\partial r_n\partial r_p}\right)_0 L/M\omega_z^2$,
are proportional to second- and third-order derivatives, all evaluated at equilibrium positions. The dynamics is captured by the Hamiltonian $\mathcal{H}\equiv K+V$, which we analyze in the normal mode picture. The corresponding diagonalisation of the harmonic potential requires more care in the heterogeneous case, because the differing masses prevent automatic diagonalisation of the kinetic energy. The normal mode transformation is achieved using mass-scaled displacements and tensors, namely $\pmb{\sigma}\coloneqq\mathbb{M}^\frac{1}{2}\pmb{\xi}$, $\mathbb{B}\coloneqq\mathbb{M}^{-\frac{1}{2}}\tilde{\mathbb{B}}\mathbb{M}^{-\frac{1}{2}}$, $C_{mnp}\coloneqq\mathbb{M}^{-\frac{1}{2}}_{mm}\mathbb{M}^{-\frac{1}{2}}_{nn}\mathbb{M}^{-\frac{1}{2}}_{pp}\tilde{C}_{mnp}$, in which case 
\begin{equation}
    \mathcal{H}=\frac{M}{2}\Big(\dot{\pmb{\sigma}}^\text{T}\dot{\pmb{\sigma}}+\omega_z^2\pmb{\sigma}^\text{T}\mathbb{B}\pmb{\sigma}+\frac{\omega_z^2}{3L}\sum_{mnp}C_{mnp}\sigma_m\sigma_n\sigma_p\Big)\,.\label{eq:hamiltonian}
\end{equation}
Diagonalization of $\mathbb{B}$ yields the normal modes $\pmb{e}_1$, $\pmb{e}_2$,...,$\pmb{e}_{3N}$ (normalized eigenvectors) and mode frequencies $\Omega_p\coloneqq\omega_z\sqrt{\lambda_p}$ (eigenvalues $\lambda_p$). The dynamics now describes the $3N$ collective displacements $\pmb{\Sigma}_p\coloneqq\pmb{e}_p^\text{T}\pmb{\sigma}$, and their coupling via
\begin{equation}
D_{oqr}\coloneqq\sum_{mnp}e^{(m)}_oe^{(n)}_qe^{(p)}_rC_{mnp}\,.\label{eq:doqr}
\end{equation} 
Introducing ${\mathbb{O}\coloneqq\text{diag}[\Omega_1^2\,\Omega_2^2\,...\,\Omega_{3N}^2]}$, and using canonical momenta ${\pmb{\Pi}\coloneqq M\dot{\pmb{\Sigma}}}$, we obtain 
\begin{equation}
\begin{split}
    \mathcal{H}&=\underbrace{\frac{\pmb{\Pi}^\text{T}\pmb{\Pi}}{2M}+\frac{M}{2}\pmb{\Sigma}^\text{T}\mathbb{O}\pmb{\Sigma}}_{\text{harmonic normal modes}}+\underbrace{\frac{M\omega_z^2}{6L}\sum_{oqr}D_{oqr}\Sigma_o\Sigma_q\Sigma_r}_{\mathclap{\text{third-order mode coupling}}}\,.\label{eq:clH}
\end{split}
\end{equation}
Figure~\ref{fig:concept}(b) illustrates the physical origin of a third-order coupling term.
Canonical quantization yields the Hamiltonian $\hat{\mathcal{H}}=\hat{H}_0+\hat{H}_\text{coup}$, with harmonic part $\hat{H}_0=\sum_{p}\hbar\Omega_p\left(\hat{a}_p^\dagger\hat{a}_p+\frac{1}{2}\right)$, and mode coupling part
\begin{equation}
\hat{H}_\text{coup}=\hbar\omega_z\Gamma_0\sum_{oqr}\Gamma_{oqr}\hat{h}_{oqr}\label{eqn:Hcoup1}\,,
\end{equation}
with $\Gamma_0\coloneqq\left(2\hbar^3\omega_z\pi^2\epsilon_0^2/MQ^4\right)^{1/6}/12$ and coupling-specific parameter $\Gamma_{oqr}\coloneqq D_{oqr}/\sqrt[4]{\lambda_o\lambda_q\lambda_r}$. Each index triplet $oqr$ designates a mode coupling, and may be realized via three types of phonon exchange processes\,\footnote{We neglect here the process $\hat{h}_0\coloneqq\hat{a}_o\hat{a}_q\hat{a}_r+\text{h.c.}$, as it does not represent a real exchange process, which, moreover, can never be on resonance.},   
\begin{equation}
 \hat{h}_{oqr}\coloneqq\hat{h}_{o\mplus r\,\Leftrightarrow\,q}+\hat{h}_{q\mplus r\,\Leftrightarrow\,o}+\hat{h}_{o\mplus q\,\Leftrightarrow\,r}
 \,,\label{eq:expandedHoqr}
\end{equation}
where 
\begin{equation}
    \begin{split}
        \hat{h}_{o\mplus r\,\Leftrightarrow\,q}&\coloneqq\hat{a}_o\hat{a}_q^\dagger\hat{a}_r+\text{h.c.}\\
        \hat{h}_{q\mplus r\,\Leftrightarrow\,o}&\coloneqq\hat{a}_o^\dagger\hat{a}_q\hat{a}_r+\text{h.c.}\\
\hat{h}_{o\mplus q\,\Leftrightarrow\,r}&\coloneqq\hat{a}_o\hat{a}_q\hat{a}_r^\dagger+\text{h.c.}\,.
    \end{split}
\end{equation}
Phonon processes are indicated by a left-right double arrow, $\Leftrightarrow$, and the notation ${o\mplus r\,\Leftrightarrow\,q}$ means that a phonon of mode $o$ and a phonon of mode $r$ are together converted to a phonon of mode $q$ (and vice versa). When the two converted phonons belong to the same mode we use the shorthand ${2o\,\Leftrightarrow\,r}$ for ${o\mplus o\,\Leftrightarrow\,r}$ [see Fig.~\ref{fig:concept}(a)].
Symmetries and combinatorics reduce the large sum of possible couplings to two basic coupling types: the set $\mathcal{M}^{(2)}$ contains ${\left|\mathcal{M}^{(2)}\right|=3N(3N-1)}$ two-mode coupling types $\mathbf{oor}$ \footnote{There are $3N$ possibilities for the first mode, $3N-1$ possibilities for the second mode.} (degenerate) with $\mathbf{o}\neq\mathbf{r}$, and $\mathcal{M}^{(3)}$ contains ${\left|\mathcal{M}^{(3)}\right|=\frac{1}{2}\left(9N^3-9N^2+2N\right)}$ three-mode coupling types $\mathbf{oqr}$ \footnote{There are $3N(3N-1)(3N-2)$ ordered triples of three distinct modes, divided by $3!$ to eliminate permutations.} (non-degenerate) with $\mathbf{o}$, $\mathbf{q}$, and $\mathbf{r}$ pairwise distinct. Each coupling type is actually an equivalence class of couplings that are identical but possess permuted indices. Accounting for these couplings via multiplicities ${m_\mathbf{oor}=3}$ and ${m_\mathbf{oqr}=6}$, and dropping fully degenerate triplets $\mathbf{o}\mathbf{o}\mathbf{o}$, we arrive at a drastically simplified expression for the coupling Hamiltonian, namely 
\begin{equation}
\hat{H}_\text{coup}=\hbar\omega_z\Gamma_0\Big(3\sum_{\mathclap{\mathcal{M}^{(2)}}}\Gamma_\mathbf{oor}\hat{h}_\mathbf{oor}+6\sum_{\mathclap{\mathcal{M}^{(3)}}}\Gamma_\mathbf{oqr}\hat{h}_\mathbf{oqr}\Big)\,.\label{eqn:Hcoup1ORBIT23}
\end{equation}
In the interaction picture w.r.t. $\hat{H}_0$ the three phonon exchange processes are
\begin{equation}
    \begin{split}
        \hat{h}_{I,o\mplus r\,\Leftrightarrow\,q}&=\hat{a}_o\hat{a}_q^\dagger\hat{a}_re^{-i(\Omega_o-\Omega_q+\Omega_r)t}+\text{h.c.}\\
        \hat{h}_{I,q\mplus r\,\Leftrightarrow\,o}&=\hat{a}_o^\dagger\hat{a}_q\hat{a}_re^{i(\Omega_o-\Omega_q-\Omega_r)t}+\text{h.c.}\\
    \hat{h}_{I,o\mplus q\,\Leftrightarrow\,r}&=\hat{a}_o\hat{a}_q\hat{a}_r^\dagger e^{-i(\Omega_o+\Omega_q-\Omega_r)t}+\text{h.c.}\,.\label{eq:hoqrint}
    \end{split}
\end{equation}
For a process $o\mplus r\Leftrightarrow q$ we define the detuning as $\delta_{o\mplus r\,\Leftrightarrow\,q}\coloneqq\Omega_o+\Omega_r-\Omega_q$ and a resonance as $\delta_{o\mplus r\,\Leftrightarrow\,q}=0$ (analogously for the other processes). The resonance conditions exclude most of the phonon processes for a given coupling type. For instance, for $\hat{h}_\mathbf{oor}$ only $\hat{h}_{o\mplus o\,\Leftrightarrow\,r}$ can be on resonance. Within a given coupling type, the resonance conditions are moreover mutually exclusive, as fulfilling two of them simultaneously would require a vanishing mode frequency. Consequently, when the system is tuned to one particular resonance, say that of coupling ${o\mplus r\,\Leftrightarrow\,q}$, this generally happens with the exclusion of all other coupling types and processes (barring accidental degeneracies between different coupling types), so that $\hat{H}_\text{coup}$ reduces to just one term,
\begin{equation}
\hat{H}_{o\mplus r\,\Leftrightarrow\,q}=\hbar\omega_z\Gamma_0\Gamma_\mathbf{oqr}m_\mathbf{oqr}\hat{h}_{o\mplus r\,\Leftrightarrow\,q}\label{eqn:Hcoup1reduced}\,.
\end{equation}
The off-diagonal matrix element of $\hat{H}_{o\mplus r\,\Leftrightarrow\,q}$ between initial state $\ket{\phi_i}$ and final state $\ket{\phi_f}$ determines the resonant energy splitting, which is twice its magnitude. Dividing this splitting by $2\pi\hbar$ yields the corresponding coupling rate
\begin{equation}
    R_{o\mplus r\,\Leftrightarrow\,q}\coloneqq \frac{\omega_z\Gamma_0m_\mathbf{oqr}}{\pi}\left|\Gamma_\mathbf{oqr}\braket{\phi_f|\hat{h}_{o\mplus r\,\Leftrightarrow\,q}|\phi_i}\right|\,.\label{eq:coupratefinal}
\end{equation}
The state-dependence is particularly important and implies, for instance, that the modes in Fock states exchange phonons faster for higher numbers of phonons.

\section{\label{sec:evaluation}Evaluation for diionic and triionic linear crystals}
The theory above is kept in a general form, with the coupling Hamiltonian~Eq.~(\ref{eqn:Hcoup1}) applicable to any heteroionic crystal. Here we analyze mode coupling in the mass-heterogeneous di- and triionic crystals summarized in Table~\ref{tab:analyzedioncrystals}. 
\begin{table*}
\centering
\scriptsize
\def\arraystretch{1.5}
\begin{tabular}{|cc|c|c|c|c|c|c|c|c|}
\hline
&&
$\bullet\,^{9}\mathrm{Be}$&
$\bullet\,^{27}\mathrm{Al}$&
$\bullet\,^{171}\mathrm{Yb}$&
$\bullet\,^{40}\mathrm{Ca}$&
$\bullet\,^{88}\mathrm{Sr}$&
$\bullet\,^{25}\mathrm{Mg}$&
$\bullet\,^{27}\mathrm{Al}$&
$\bullet\,^{40}\mathrm{Ca}$
\\
&&
$\circ\,^{9}\mathrm{Be}$&
$\circ\,^{25}\mathrm{Mg}$&
$\circ\,^{138}\mathrm{Ba}$&
$\circ\,^{27}\mathrm{Al}$&
$\circ\,^{43}\mathrm{Ca}$&
$\circ\,^{9}\mathrm{Be}$&
$\circ\,^{9}\mathrm{Be}$&
$\circ\,^{9}\mathrm{Be}$
\\
\hline

\multicolumn{2}{|r|}{$\mu$}
&1.00
&1.08
&1.24
&1.48
&2.05
&2.78
&3.00
&4.44
\\
\hline

\multirow{5}{*}{$\epsilon_{\mathrm{PT}}$}
&\twoionREF
&0.816
&0.800
&0.769
&0.726
&0.644
&0.568
&0.549
&0.460
\\

&\threeasionREF
&\multirow{4}{*}{0.587}
&0.583
&0.574
&0.558
&0.517
&0.466
&0.452
&0.383
\\

&\threeasiontwoREF
&
&0.591
&0.596
&0.601
&0.607
&0.610
&0.611
&0.613
\\

&\threecsionREF
&
&0.572
&0.545
&0.509
&0.447
&0.392
&0.379
&0.317
\\

&\threecsioninvREF
&
&0.602
&0.628
&0.661
&0.713
&0.754
&0.763
&0.799
\\
\hline
\end{tabular}

\caption{Investigated linear crystals (reference species underlined; relative mass $\mu$; phase transition points $\epsilon_\text{PT}$).}
\label{tab:analyzedioncrystals}
\end{table*}

The considered trap model is radially isotropic (both radial directions, $x$ and $y$, are electromagnetically identical). For numerical evaluation of equilibrium positions, normal modes, coupling tensor~Eq.~(\ref{eq:doqr}), and resonance conditions, we outline the adaption of theory to code in Appendix~\ref{app:determination}. The most important question concerns the control parameter, which varies with ion trap experiments. In order to present general results, we consider a generic trap, and introduce the dimensionless axial confinement parameter
\begin{equation}
    \epsilon\coloneqq\frac{\omega_z}{\omega_d}\label{eq:epsilon}
\end{equation}
as the main control parameter, where $\omega_d\coloneqq\sqrt{\omega_x^2+\omega_y^2+\omega_z^2}/\sqrt{2}$, with secular frequencies $\omega_x,\,\omega_y,\,\omega_z$ of the reference ion. When the secular frequencies are expressed in terms of specific trap parameters, $\epsilon$ can be converted to other control parameters. The linear crystal regime we are concerned with here is contained in the interval ${0<\epsilon<\epsilon_\text{PT}}$, where $\epsilon_\text{PT}$ is the critical compression at which a phase transition (from linear to 3D crystal) is initiated. The main results tabulated here are: (i) location of resonances, namely $\epsilon_\text{Res}$, for which mode frequencies fulfill a desired resonance condition (details in Appendix~\ref{app:res}); (ii) corresponding coupling rates~Eq.~(\ref{eq:coupratefinal}). Calculations are performed with three decimal places (Hz-accuracy), which is better than what is needed experimentally (noise and drift limitations) and theoretically (higher-order contributions and off-resonance effects are not included). We therefore give values with one decimal place (100\,Hz accuracy), with a few exceptions. The numbers given depend on two choices: (i) the choice of reference species (which we always indicate); (ii) reference secular frequency (we chose $\omega_z=2\pi\times 1\,$MHz). The effect of $\omega_z$ is direct (coupling rate~Eq.~(\ref{eq:coupratefinal}) and $\Gamma_0$), while that of species choice is more indirect and requires a more careful consideration, though, ultimately, it is accommodated without difficulties (Appendix~\ref{app:refspecies}).\par
Before we start, we introduce a convenient notation for normal modes, whose  main characteristics are the set of relative phases (sign of eigenvector entries) with which ions oscillate with respect to each other. For linear crystals, single-headed arrows such as $\rightarrow$ and $\leftarrow$ denote displacements from equilibrium, while a dot $\cdot$ indicates zero displacement. Table~\ref{tab:modesymbols} summarizes our mode symbols. 
\begin{table*}
\centering
\scriptsize
\def\arraystretch{1.5}
\begin{tabular}{|c|c|c|c|c|c|c|}
\hline
Crystal&\multicolumn{3}{c|}{Radial modes}&\multicolumn{3}{c|}{Axial modes}\\\hline
 $[\circ\,\circ]$ and \twoion&$[\uparrow\,\uparrow]$&&$[\uparrow\,\downarrow]$&$[\leftarrow\,\rightarrow]$&&$[\rightarrow\,\rightarrow]$\\
 \threeasion\, with $M_\bullet>M_\circ$&$[\uparrow\,\uparrow\,\uparrow]$&$[\uparrow\,\uparrow\,\downarrow]$&$[\uparrow\,\downarrow\,\downarrow]\rightsquigarrow[\uparrow\,\downarrow\,\uparrow]$&$[\rightarrow\,\leftarrow\,\rightarrow]$&$[\leftarrow\,\rightarrow\,\rightarrow]$&$[\rightarrow\,\rightarrow\,\rightarrow]$\\
 \threeasion\, with $M_\bullet<M_\circ$&$[\uparrow\,\uparrow\,\uparrow]$&$[\uparrow\,\downarrow\,\downarrow]$&$[\uparrow\,\downarrow\,\uparrow]$&$[\rightarrow\,\leftarrow\,\rightarrow]$&$[\leftarrow\,\leftarrow\,\rightarrow]$&$[\rightarrow\,\rightarrow\,\rightarrow]$\\
 $[\circ\,\circ\,\circ]$ and \threecsion&$[\uparrow\,\uparrow\,\uparrow]$&$[\uparrow\,\cdot\,\downarrow]$&$[\uparrow\,\downarrow\,\uparrow]$&$[\rightarrow\,\leftarrow\,\rightarrow]$&$[\leftarrow\,\cdot\,\rightarrow]$&$[\rightarrow\,\rightarrow\,\rightarrow]$\\\hline
\end{tabular}
\caption{Mode symbols to organize modes and their coupling pictorially in the isotropic case. The meaning of $[\uparrow\,\downarrow\,\downarrow]\rightsquigarrow[\uparrow\,\downarrow\,\uparrow]$ is explained in the discussion of the results for mass-heteroionic triionic asymmetric crystal.}
\label{tab:modesymbols}
\end{table*}
For the map between sign of eigenvector entry and symbol we use the signature convention $\uparrow\,\equiv+1$, $\downarrow\,\equiv-1$, $\rightarrow\,\equiv+1$, $\leftarrow\,\equiv-1$.

\subsection{\label{sec:evaldiionic}Mass-heteroionic diionic crystal}
The diionic crystal $[\circ\,\bullet]$ is a basic crystal type for many ion trap experiments, and the starting point for the evaluation of the mode coupling theory. Table~\ref{tab:crystal_comparison_two_ions} compares intrinsic third-order mode coupling in various diionic crystals.
\begin{table*}
\centering
\scriptsize
\def\arraystretch{1.5}
\begin{tabular}{|c|c|c|c|c|c|c|c|c|c|c|c|c|c|c|c|}
 \hline\multirow{2}{*}{Crystal}&\multicolumn{3}{c|}{$2[\uparrow \,\downarrow]\Leftrightarrow[\leftarrow\,\rightarrow ]$}&\multicolumn{3}{c|}{$2[\uparrow\,\downarrow]\Leftrightarrow[\rightarrow\,\rightarrow]$}&\multicolumn{3}{c|}{$[\uparrow\,\downarrow]\mplus[\uparrow \,\uparrow]\Leftrightarrow[\leftarrow\,\rightarrow]$}&\multicolumn{3}{c|}{$[\uparrow\,\downarrow]\mplus[\leftarrow\,\rightarrow]\Leftrightarrow[\uparrow \,\uparrow]$}&\multicolumn{3}{c|}{$[\uparrow\,\downarrow]\mplus[\rightarrow\,\rightarrow]\Leftrightarrow[\uparrow \,\uparrow]$}\\
 &$\epsilon_\text{Res}$&$D$&$R$&$\epsilon_\text{Res}$&$D$&$R$&$\epsilon_\text{Res}$&$D$&$R$&$\epsilon_\text{Res}$&$D$&$R$&$\epsilon_\text{Res}$&$D$&$R$\\\hline
 $^{9}$Be\textemdash$^9$Be&0.667&3.4&6.8&0.756&0&0&---&0&0&---&0&0&---&0&0\\\hline
$^{25}$Mg\textemdash$^{27}$Al&0.652&3.1&5.4&0.741&0.1&0.2&0.725&0.4&1.0&0.044&1.6&0.2&0.076&0.03&0.01\\\hline
 $^{138}$Ba\textemdash$^{171}$Yb&0.618&2.5&3.4&0.710&0.1&0.4&0.700&0.9&1.8&0.117&1.4&0.3&0.206&0.1&0.04\\\hline
 \multirow{2}{*}{$^{27}$Al\textemdash$^{40}$Ca}&\multirow{2}{*}{0.565}&\multirow{2}{*}{1.7}&\multirow{2}{*}{3.2}&\multirow{2}{*}{0.665}&\multirow{2}{*}{0.2}&\multirow{2}{*}{0.8}&\multirow{2}{*}{0.670}&\multirow{2}{*}{1.1}&\multirow{2}{*}{3.3}&\multirow{2}{*}{0.204}&\multirow{2}{*}{1.3}&\multirow{2}{*}{0.7}&0.377&0.1&0.2\\
 &&&&&&&&&&&&&0.716&0.1&0.6\\\hline
 $^{43}$Ca\textemdash$^{88}$Sr&0.462&0.9&1.7&0.579&0.2&0.8&0.619&1.1&3.9&0.337&1.0&1.1&---&---&---\\\hline
 $^{9}$Be\textemdash$^{25}$Mg&0.373&0.6&1.5&0.503&0.1&0.9&---&---&---&0.445&0.9&2.3&---&---&---\\\hline
 \multirow{2}{*}{$^{9}$Be\textemdash$^{27}$Al}&\multirow{2}{*}{0.352}&\multirow{2}{*}{0.5}&\multirow{2}{*}{1.3}&\multirow{2}{*}{0.485}&\multirow{2}{*}{0.1}&\multirow{2}{*}{0.8}&\multirow{2}{*}{---}&\multirow{2}{*}{---}&\multirow{2}{*}{---}&0.477&0.9&2.8&\multirow{2}{*}{---}&\multirow{2}{*}{---}&\multirow{2}{*}{---}\\
 &&&&&&&&&&0.547$^\dagger$&0.9&8.1&&&\\\hline
 $^{9}$Be\textemdash$^{40}$Ca&0.258&0.3&0.8&0.401&0.1&0.6&---&---&---&---&---&---&---&---&---\\\hline
\end{tabular}
\caption{Resonances (found at $\epsilon_\text{Res}$) in isotropic $[\circ\,\bullet]$ crystals (--- indicates that no resonance exists). In the homoionic crystal $^{9}$Be\textemdash$^{9}$Be, entries with $D=0$ mark couplings that vanish identically because they involve an uncoupled COM mode. The accidental frequency match at $\epsilon_\text{Res}=0.756$ is nevertheless included for completeness. The entry marked $^\dagger$ lies within $3\times10^{-3}$ of $\epsilon_\text{PT}$ and thus describes an operating point in the immediate vicinity of the phase transition. The rates $R$ are calculated for transitions between the states $\ket{2_o,0_r}$ and $\ket{0_o,1_r}$ (degenerate case) or $\ket{1_o,1_r,0_q}$ and $\ket{0_o,0_r,1_q}$ (non-degenerate case), and are given in kHz. All values use $\circ$ as a reference species.}
\label{tab:crystal_comparison_two_ions}
\end{table*}
The (absolute) values for $D$, and therefore $R$, are given for the quoted $\epsilon_\text{Res}$. The coupling ${2[\uparrow \,\downarrow]\Leftrightarrow[\leftarrow\,\rightarrow]}$ resembles the parametric downconversion process in quantum optics, and was experimentally realized in homoionic crystals (with two $^{174}$Yb ions \cite{Ding2017}). It is the only resonance found in linear homoionic diionic crystals, and we refer to it as the standard coupling. In Table~\ref{tab:crystal_comparison_two_ions}, its coupling rate decreases as the mass ratio $M_\text{heavy}/M_\text{light}$ increases. This trend can be understood in terms of mode participation. As the mass ratio grows, the normal modes become increasingly localized on one species, an effect known from coupled mechanical oscillators: if $p$ is a $\circ$-mode, then ${|e_p^{(n_\circ)}|\gg|e_p^{(n_\bullet)}|}$, i.e. the $\circ$-ion participates strongly in the mass-scaled motion, and the $\bullet$-ion only weakly (analogously for a $\bullet$-mode). Which species dominates which mode follows from the secular frequencies $\omega_{mi}$. For a large mass ratio, the axial in-phase mode $[\rightarrow\,\rightarrow]$ is dominated by the heavier ion, while the axial out-of-phase mode $[\leftarrow\,\rightarrow]$ is dominated by the lighter ion, so the higher-frequency axial mode belongs to the lighter species. The same frequency ordering applies radially: the lighter ion has the higher radial secular frequency, and the higher-frequency mode $[\uparrow\,\uparrow]$ is dominated by its motion, while the lower-frequency mode $[\uparrow\,\downarrow]$ is dominated by the heavier ion. The species associated with the in-phase and out-of-phase modes are thus reversed between axial and radial motion, and since $\circ$ is the lighter ion for all crystals in Table~\ref{tab:crystal_comparison_two_ions}, the standard coupling becomes symbolically ${2\bullet\Leftrightarrow\circ}$ as the mass ratio increases. Herein lies the suppression: because the third-order Coulomb interaction is built from relative displacements, the coupling inherits the relative displacement per phonon of each participating mode, and for the heavy-ion-dominated mode $[\uparrow\,\downarrow]$ this displacement is reduced by the larger mass. As $[\uparrow\,\downarrow]$ enters the coupling twice, the reduction acts twice. Mode frequencies and the resonance location also affect the rate. For comparison, the non-degenerate coupling ${[\uparrow\,\downarrow]\mplus[\uparrow\,\uparrow]\Leftrightarrow[\leftarrow\,\rightarrow]}$ contains the heavy-ion-dominated radial mode only once. Its tabulated $D$ rises from $0.4$ to $1.1$ as $\mu$ increases from $1.08$ to $2.05$, consistent with a different participation dependence.\par
As the $[\uparrow \,\downarrow]$ mode frequency gradually falls to zero (reached at the phase transition) with increasing $\epsilon$, twice its frequency sweeps through the axial frequencies, which are constant when the axial trap frequency is fixed. Thus, each of the resonance conditions ${2\Omega_{[\uparrow \,\downarrow]}=\Omega_{[\leftarrow\,\rightarrow]}}$ and ${2\Omega_{[\uparrow \,\downarrow]}=\Omega_{[\rightarrow\,\rightarrow]}}$ is met at some value of $\epsilon$. The second condition is also met in the homoionic crystal ($\epsilon_\text{Res}=0.756$), yet the mode $[\rightarrow\,\rightarrow]$ is never coupled in the homoionic case, because there it corresponds to the center-of-mass (COM) motion, in which all ions move uniformly \cite{Morigi2001}. Without relative motion, Coulomb forces are not active, and no coupling is induced. For two ions, the COM and relative coordinates, which have associated masses $M_\circ+M_\bullet$ and $M_\circ M_\bullet/(M_\circ+M_\bullet)$, respectively, are mixed when the masses differ, so they are not themselves normal modes. As a consequence, in a mass-heteroionic crystal, the lighter ion oscillates with a smaller amplitude than the heavier ion in the axial in-phase mode [Fig.~\ref{fig:concept}(c)], and, unlike the homoionic COM mode, this in-phase mode involves relative motion. We refer to this heteroionic in-phase mode (a superposition of center-of-mass and relative motion) as the COM-derived mode. It is the relative-motion component that permits the coupling ${2[\uparrow\,\downarrow]\Leftrightarrow[\rightarrow\,\rightarrow]}$, which makes it, in essence, a weaker version of the coupling ${2[\uparrow \,\downarrow]\Leftrightarrow[\leftarrow\,\rightarrow]}$. As a result, $D$ is much smaller than for its parent coupling.\par
The last three couplings in Table~\ref{tab:crystal_comparison_two_ions} are also active, although not every crystal exhibits a resonance for each of them. We see that each coupling involves $[\uparrow\,\downarrow]$ once directly, and a second time either directly or indirectly, through the relative-motion component of $[\uparrow\,\uparrow]$. By the same reasoning as above, the radial in-phase mode $[\uparrow\,\uparrow]$ is a COM mode in a homoionic crystal, but acquires a relative-motion component in a heteroionic crystal. Thus, in essence, all these couplings are variants of ${2[\uparrow \,\downarrow]\Leftrightarrow[\leftarrow\,\rightarrow]}$, motivating the term standard coupling.  Purely axial couplings are not included among the ($\epsilon$-tuned) resonances, since the axial frequencies are independent of $\epsilon$, and none of the mass ratios considered here satisfies an axial resonance condition.\par
Resonances are relatively sparse, because they require two or three eigenvalues to stand in a strict relationship. For most couplings, such fortuitous conditions do not materialize. A single coupling can, however, be resonant at more than one value of $\epsilon$. In our list of diionic crystals, $^{27}$Al\textemdash$^{40}$Ca exhibits two resonances for the coupling $[\uparrow\,\downarrow]\mplus[\rightarrow\,\rightarrow]\Leftrightarrow[\uparrow \,\uparrow]$. The detuning for this process is $\delta(\epsilon)=\Omega_{[\uparrow\,\downarrow]}+\Omega_{[\rightarrow\,\rightarrow]}-\Omega_{[\uparrow\,\uparrow]}$. Its behavior is connected to a special degeneracy at the phase transition in the homoionic limit. At $\epsilon_\mathrm{PT}$, the soft-mode frequency $\Omega_{[\uparrow\,\downarrow]}$ vanishes for all $\mu$. In addition, in the homoionic limit $\mu=1$, the radial in-phase mode $[\uparrow\,\uparrow]$ and the axial in-phase mode $[\rightarrow\,\rightarrow]$ also have the same frequency. Thus, $\delta(\epsilon_\mathrm{PT})=0$, which means that the boundary degeneracy provides an additional route to satisfying the resonance condition (the usual frequency-matching condition does not, in general, require degenerate modes, of course). The phase-transition point itself is not a usable operating point, as the linear crystal is at its stability boundary. However, for $\mu>1$, mass heterogeneity lifts the degeneracy, while also giving the radial in-phase mode a relative-motion component. This can change the detuning curve for the coupling, which generally has a hump shape: it is negative at small $\epsilon$, rises to a single maximum, and then falls back to a negative value at the phase transition, where ${\delta(\epsilon_\mathrm{PT})=\Omega_{[\rightarrow\,\rightarrow]}-\Omega_{[\uparrow\,\uparrow]}<0}$ for $\mu>1$. For mass ratios just above unity, this maximum is positive, so the detuning crosses zero twice, once on either side of the maximum. As $\mu$ increases, the maximum decreases, and once it drops below zero, the curve is negative throughout and no resonance remains. For $^{27}$Al\textemdash$^{40}$Ca, with $\mu=1.48$, both crossings are resolved. A targeted, finer evaluation also indicates a second crossing for $^{138}$Ba\textemdash$^{171}$Yb ($\mu=1.24$) and $^{25}$Mg\textemdash$^{27}$Al ($\mu=1.08$), whose mass ratios lie closer to the homoionic limit. These crossings occur very close to $\epsilon_\mathrm{PT}$, beyond the sampled range of our resonance search, which ends at $\epsilon_\text{PT}-10^{-3}$ (Appendix~\ref{app:res}). They are therefore absent from the table, although the detuning curves do cross zero. This behavior illustrates both the role of the phase-transition boundary in generating additional resonances and the need to examine near-resonances when mapping the full coupling landscape.
A second double resonance of a different origin appears for $^{9}$Be\textemdash$^{27}$Al in the coupling ${[\uparrow\,\downarrow]\mplus[\leftarrow\,\rightarrow]\Leftrightarrow[\uparrow\,\uparrow]}$. Here no boundary degeneracy exists: at $\mu=1$ the stretch mode has $\Omega_{[\leftarrow\,\rightarrow]}=\sqrt{3}\,\omega_z$, while $\Omega_{[\uparrow\,\uparrow]}=\omega_z$ at the transition, so the detuning remains positive at $\epsilon_\mathrm{PT}$ and a second crossing is impossible near the homoionic limit. Instead, with increasing mass contrast the in-phase radial frequency at the phase transition rises and happens to meet the stretch-mode frequency at $\mu\approx3$, so that for $^{9}$Be\textemdash$^{27}$Al the detuning again crosses zero twice ($\epsilon_\text{Res}=0.477$ and $\epsilon_\text{Res}=0.547$). $^{9}$Be\textemdash$^{40}$Ca ($\mu=4.4$) lies beyond this coincidence and shows no resonance for this coupling.

\subsection{\label{sec:evaltriioniccentro}Mass-heteroionic triionic centrosymmetric crystal}
The Coulomb interaction in a triionic homoionic linear Coulomb crystal $[\circ\,\circ\,\circ]$ supports a variety of mode couplings whose dimensionless coupling coefficients are species-independent, but only two of which are on resonance, as documented in Table~\ref{tab:crystal_comparison_three_cs_ions}.
\begin{table*}
\centering
\scriptsize
\def\arraystretch{1.5}
\begin{tabular}{|c|c|c|c|c|c|c|c|c|c|c|c|c|c|c|c|c|c|c|}
\hline
 \multirow{4}{*}{Crystal}&\multicolumn{3}{c|}{$2[\uparrow\,\downarrow\,\uparrow]$}&\multicolumn{3}{c|}{$[\uparrow\, \downarrow \,\uparrow ]\mplus[\uparrow\, \uparrow \,\uparrow ]$}&\multicolumn{3}{c|}{$[\uparrow\, \downarrow \,\uparrow ]\mplus[\leftarrow\, \cdot\, \rightarrow ]$}&\multicolumn{3}{c|}{$[\uparrow\,\downarrow\,\uparrow]\mplus[\uparrow\,\cdot\,\downarrow]$}&\multicolumn{3}{c|}{$[\uparrow\, \downarrow \,\uparrow ]\mplus[\rightarrow\, \leftarrow\, \rightarrow ]$}&\multicolumn{3}{c|}{$[\uparrow\, \downarrow \,\uparrow ]\mplus[\rightarrow\, \rightarrow\, \rightarrow ]$}\\
 &\multicolumn{3}{c|}{$\Leftrightarrow$}&\multicolumn{3}{c|}{$\Leftrightarrow$}&\multicolumn{3}{c|}{$\Leftrightarrow$}&\multicolumn{3}{c|}{$\Leftrightarrow$}&\multicolumn{3}{c|}{$\Leftrightarrow$}&\multicolumn{3}{c|}{$\Leftrightarrow$}\\
 &\multicolumn{3}{c|}{$[\leftarrow\,\cdot\,\rightarrow]$}&\multicolumn{3}{c|}{$[\leftarrow\, \cdot\, \rightarrow ]$}&\multicolumn{3}{c|}{$[\uparrow\, \uparrow \,\uparrow ]$}&\multicolumn{3}{c|}{$[\rightarrow\,\leftarrow\,\rightarrow]$}&\multicolumn{3}{c|}{$[\uparrow\, \cdot \,\downarrow ]$}&\multicolumn{3}{c|}{$[\uparrow\, \cdot \,\downarrow ]$}\\
&$\epsilon_\text{Res}$&$D$&$R$&$\epsilon_\text{Res}$&$D$&$R$&$\epsilon_\text{Res}$&$D$&$R$&$\epsilon_\text{Res}$&$D$&$R$&$\epsilon_\text{Res}$&$D$&$R$&$\epsilon_\text{Res}$&$D$&$R$\\\hline
$^{40}$Ca\textemdash$^{9}$Be\textemdash$^{40}$Ca&0.671&2.3&3.6&---&---&---&---&---&---&0.395&5.3&2.8&---&---&---&---&---&---\\\hline
$^{27}$Al\textemdash$^{9}$Be\textemdash$^{27}$Al&0.656&2.8&4.7&---&---&---&---&---&---&0.450&4.7&3.5&---&---&---&---&---&---\\\hline
$^{25}$Mg\textemdash$^{9}$Be\textemdash$^{25}$Mg&0.651&2.9&5.0&---&---&---&---&---&---&0.460&4.7&3.7&---&---&---&---&---&---\\\hline
\multirow{2}{*}{$^{88}$Sr\textemdash$^{43}$Ca\textemdash$^{88}$Sr}&\multirow{2}{*}{0.629}&\multirow{2}{*}{3.7}&\multirow{2}{*}{5.1}&\multirow{2}{*}{---}&\multirow{2}{*}{---}&\multirow{2}{*}{---}&0.628&4.0&4.5&\multirow{2}{*}{0.498}&\multirow{2}{*}{4.6}&\multirow{2}{*}{3.7}&\multirow{2}{*}{---}&\multirow{2}{*}{---}&\multirow{2}{*}{---}&\multirow{2}{*}{---}&\multirow{2}{*}{---}&\multirow{2}{*}{---}\\
&&&&&&&0.645&4.0&4.9&&&&&&&&&\\\hline
$^{40}$Ca\textemdash$^{27}$Al\textemdash$^{40}$Ca&0.593&4.7&7.4&---&---&---&0.266&2.9&1.3&0.525&5.0&5.5&---&---&---&---&---&---\\\hline
$^{171}$Yb\textemdash$^{138}$Ba\textemdash$^{171}$Yb&0.565&5.0&6.2&0.627$^\dagger$&1.2&3.9&0.135&2.6&0.5&0.527&5.2&4.9&---&---&---&---&---&---\\\hline
$^{27}$Al\textemdash$^{25}$Mg\textemdash$^{27}$Al&0.539&4.9&8.2&0.599$^\dagger$&0.4&1.6&0.046&2.3&0.2&0.522&4.9&7&---&---&---&0.601$^\dagger$&0.04&0.3\\ \hline
 $^{9}$Be\textemdash$^9$Be\textemdash$^{9}$Be&0.523&4.7&9.5&0.584&0&0&0.575&0&0&0.518&4.7&8.4&---&---&---&0.545&0&0\\\hline
 \multirow{2}{*}{$^{25}$Mg\textemdash$^{27}$Al\textemdash$^{25}$Mg}&\multirow{2}{*}{0.507}&\multirow{2}{*}{4.4}&\multirow{2}{*}{7.5}&\multirow{2}{*}{0.569$^\dagger$}&\multirow{2}{*}{0.4}&\multirow{2}{*}{1.5}&\multirow{2}{*}{0.043}&\multirow{2}{*}{2.1}&\multirow{2}{*}{0.2}&\multirow{2}{*}{0.512}&\multirow{2}{*}{4.5}&\multirow{2}{*}{7.1}&\multirow{2}{*}{0.032}&\multirow{2}{*}{3.6}&\multirow{2}{*}{0.2}&0.563&0.04&0.2\\
 &&&&&&&&&&&&&&&&0.077&0.03&0.006\\\hline
 \multirow{2}{*}{$^{138}$Ba\textemdash$^{171}$Yb\textemdash$^{138}$Ba}&\multirow{2}{*}{0.476}&\multirow{2}{*}{3.8}&\multirow{2}{*}{4.9}&\multirow{2}{*}{0.543$^\dagger$}&\multirow{2}{*}{0.8}&\multirow{2}{*}{3.0}&\multirow{2}{*}{0.115}&\multirow{2}{*}{2.0}&\multirow{2}{*}{0.4}&\multirow{2}{*}{0.500}&\multirow{2}{*}{4.0}&\multirow{2}{*}{5.3}&\multirow{2}{*}{0.087}&\multirow{2}{*}{3.3}&\multirow{2}{*}{0.4}&0.513&0.1&0.2\\
 &&&&&&&&&&&&&&&&0.222&0.08&0.04\\\hline
 $^{27}$Al\textemdash$^{40}$Ca\textemdash$^{27}$Al&0.433&3.0&5.1&---&---&---&0.199&1.8&0.9&0.483&3.4&7.1&0.156&2.9&1.0&---&---&---\\\hline
 \multirow{2}{*}{$^{43}$Ca\textemdash$^{88}$Sr\textemdash$^{43}$Ca}&\multirow{2}{*}{0.356}&\multirow{2}{*}{2.0}&\multirow{2}{*}{3.0}&\multirow{2}{*}{---}&\multirow{2}{*}{---}&\multirow{2}{*}{---}&0.351&1.5&1.9&\multirow{2}{*}{0.445$^\dagger$}&\multirow{2}{*}{2.6}&\multirow{2}{*}{10.6}&\multirow{2}{*}{0.276}&\multirow{2}{*}{2.4}&\multirow{2}{*}{1.9}&\multirow{2}{*}{---}&\multirow{2}{*}{---}&\multirow{2}{*}{---}\\
 &&&&&&&0.429&1.4&3.3&&&&&&&&&\\\hline
 $^{9}$Be\textemdash$^{25}$Mg\textemdash$^{9}$Be&0.289&1.3&2.7&---&---&---&---&---&---&---&---&---&---&---&---&---&---&---\\\hline
 $^{9}$Be\textemdash$^{27}$Al\textemdash$^{9}$Be&0.274&1.2&2.4&---&---&---&---&---&---&---&---&---&---&---&---&---&---&---\\\hline
 $^{9}$Be\textemdash$^{40}$Ca\textemdash$^{9}$Be&0.203&0.8&1.5&---&---&---&---&---&---&---&---&---&---&---&---&---&---&---\\\hline
\end{tabular}
\caption{Resonances (found at $\epsilon_\text{Res}$) in isotropic \threecsion\, crystals (--- indicates that no resonance exists), with inclusion of a homoionic crystal $[\circ\,\circ\,\circ]$. In the latter, entries with $D=0$ mark couplings that vanish identically because they involve an uncoupled COM mode. The accidental frequency matches are nevertheless quoted, as in Table~\ref{tab:crystal_comparison_two_ions}. The mode $[\uparrow\, \downarrow \,\uparrow ]$ characterizes all the couplings listed here. Table~\ref{tab:crystal_comparison_three_cs_ions_2} lists those characterized by $[\uparrow\, \cdot \,\downarrow ]$. Entries marked $^\dagger$ lie within $3\times10^{-3}$ of $\epsilon_\text{PT}$ and thus describe operating points in the immediate vicinity of the phase transition. The rates $R$ are calculated for transitions between the states $\ket{2_o,0_r}$ and $\ket{0_o,1_r}$ (degenerate case), or $\ket{1_o,1_r,0_q}$ and $\ket{0_o,0_r,1_q}$ (non-degenerate case), and are given in kHz. All values use $\circ$ as a reference species.}
\label{tab:crystal_comparison_three_cs_ions}
\end{table*}
The phase transition inducing mode is $[\uparrow\,\downarrow\,\uparrow]$, which is the triionic equivalent to the diionic mode $[\uparrow\,\downarrow]$. When the crystal is compressed axially ($\epsilon$ increased), the mode frequency $\Omega_{[\uparrow\,\downarrow\,\uparrow]}$ drops, and crosses all axial frequencies so that each of the conditions ${2\Omega_{[\uparrow\,\downarrow\,\uparrow]}=\Omega_{[\rightarrow\,\rightarrow\,\rightarrow]}}$, ${2\Omega_{[\uparrow\,\downarrow\,\uparrow]}=\Omega_{[\rightarrow\,\leftarrow\,\rightarrow]}}$, and ${2\Omega_{[\uparrow\,\downarrow\,\uparrow]}=\Omega_{[\leftarrow\,\cdot\,\rightarrow]}}$ is fulfilled for some $\epsilon$. However, only the coupling ${2[\uparrow\,\downarrow\,\uparrow]\Leftrightarrow[\leftarrow\,\cdot\,\rightarrow]}$ is active, with ${D=4.7}$, and a resonance is found at ${\epsilon_\text{Res}=0.523}$. Its experimental realization with $^{174}$Yb ions is reported in Ref.~\cite{Ding2017b}. The other two frequency matches are forbidden by reflection symmetry: the soft mode $[\uparrow\,\downarrow\,\uparrow]$ is even under reflection about the crystal center, whereas both $[\rightarrow\,\leftarrow\,\rightarrow]$ and $[\rightarrow\,\rightarrow\,\rightarrow]$ are odd. Since the third-order Coulomb interaction is reflection-invariant, its coupling coefficient vanishes unless the product of the three mode parities is even \cite{Marquet2003}.

Replacement of $[\uparrow\,\downarrow\,\uparrow]$ with $[\uparrow\, \cdot \,\downarrow]$ yields the coupling ${2[\uparrow\, \cdot \,\downarrow]\Leftrightarrow[\leftarrow \,\cdot \,\rightarrow]}$, which is active with ${D=2.0}$. This and the other couplings involving $[\uparrow\, \cdot \,\downarrow]$ are collected in Table~\ref{tab:crystal_comparison_three_cs_ions_2}. This value carries over from homoionic to centrosymmetric heteroionic crystals (under the provision that the outer ions are taken as reference), because the central ion does not participate in either of the two modes coupled. A resonance for this coupling requires that $2{\Omega_{[\uparrow\, \cdot\, \downarrow]}}$ crosses ${\Omega_{[\leftarrow\, \cdot\, \rightarrow]}}$ before the phase transition. The two modes have zero displacement of the central ion, so their frequencies and this resonance condition are independent of the central-ion mass (the resonance occurs at $\epsilon_\text{Res}=2/3$). The phase-transition point, by contrast, depends on $\mu$: as the central-to-outer mass ratio increases, the transition-inducing mode softens at a smaller $\epsilon$, and the instability can pre-empt this fixed crossing. Therefore, the crossing -- and hence the resonance -- is accessible only when $\epsilon_\mathrm{PT}>2/3$. In the crystals studied here, this holds for the crystals with $\mu\leq43/88$.
The double resonance of the coupling ${[\uparrow\,\downarrow\,\uparrow]\mplus[\leftarrow\,\cdot\,\rightarrow]\Leftrightarrow[\uparrow\,\uparrow\,\uparrow]}$ for the Ca/Sr crystals in Table~\ref{tab:crystal_comparison_three_cs_ions} has yet another origin. The central ion is at rest in the mode $[\leftarrow\,\cdot\,\rightarrow]$, so ${\Omega_{[\leftarrow\,\cdot\,\rightarrow]}=\sqrt{3}\,\omega_z}$ independently of the central-ion mass. Since the soft mode vanishes at the transition, a second crossing requires ${\Omega_{[\uparrow\,\uparrow\,\uparrow]}(\epsilon_\mathrm{PT})>\sqrt{3}\,\omega_z}$ (so that the detuning is negative at the transition). In the homoionic limit ${\Omega_{[\uparrow\,\uparrow\,\uparrow]}(\epsilon_\mathrm{PT})=\sqrt{12/5}\,\omega_z<\sqrt{3}\,\omega_z}$, so no second crossing exists there. Mass contrast in either direction raises $\Omega_{[\uparrow\,\uparrow\,\uparrow]}(\epsilon_\mathrm{PT})$ past this threshold, while too large a contrast keeps the detuning negative throughout the linear range and removes the resonance altogether. In our species set only the Ca/Sr combinations fall inside this window, in both mass orderings. The closely related coupling ${[\uparrow\,\downarrow\,\uparrow]\mplus[\uparrow\,\uparrow\,\uparrow]\Leftrightarrow[\leftarrow\,\cdot\,\rightarrow]}$ is governed by the same threshold with the roles interchanged. Its detuning at the transition equals ${\Omega_{[\uparrow\,\uparrow\,\uparrow]}(\epsilon_\mathrm{PT})-\sqrt{3}\,\omega_z}$, which becomes negative only very close to the phase transition for small mass contrast (near-homoionic crystals).
The three exact zeros of $D$ in the homoionic row of Table~\ref{tab:crystal_comparison_three_cs_ions} are the same COM suppressions discussed for diionic crystals: the corresponding couplings involve either the radial in-phase COM mode $[\uparrow\,\uparrow\,\uparrow]$ or the axial COM mode $[\rightarrow\,\rightarrow\,\rightarrow]$, which produce no relative displacement and hence do not modulate the Coulomb interaction. In heteroionic crystals these modes are acquire relative motion, so the corresponding coefficients need not vanish.
The double resonances of the coupling ${[\uparrow\,\downarrow\,\uparrow]\mplus[\rightarrow\,\rightarrow\,\rightarrow]\Leftrightarrow[\uparrow\,\cdot\,\downarrow]}$ in Table~\ref{tab:crystal_comparison_three_cs_ions} ($^{25}$Mg\textemdash$^{27}$Al\textemdash$^{25}$Mg and $^{138}$Ba\textemdash$^{171}$Yb\textemdash$^{138}$Ba) follow a fourth pattern, this time adding a second resonance at the low end. The primary resonance near the transition already exists in the homoionic limit, since ${\Omega_{[\uparrow\,\cdot\,\downarrow]}(\epsilon_\mathrm{PT})=\sqrt{7/5}\,\omega_z>\Omega_{[\rightarrow\,\rightarrow\,\rightarrow]}=\omega_z}$, although the coupling vanishes there. Mass heterogeneity does two things at once: it activates the coupling, and it drives the detuning to large negative values for {\it small} $\epsilon$, which adds the second, low-$\epsilon$ crossing. For larger mass contrast the detuning remains negative throughout the linear range and both crossings disappear, as the empty entries show.
\begin{table*}
\centering
\scriptsize
\def\arraystretch{1.5}
\begin{tabular}{|c|c|c|c|c|c|c|c|c|c|c|c|c|c|c|c|}
\hline
 \multirow{4}{*}{Crystal}&\multicolumn{3}{c|}{$2[\uparrow\,\cdot\,\downarrow]$}&\multicolumn{3}{c|}{$[\uparrow\, \cdot \,\downarrow ]\mplus[\rightarrow\, \leftarrow\, \rightarrow ]$}&\multicolumn{3}{c|}{$[\uparrow\, \cdot \,\downarrow ]\mplus[\uparrow\, \downarrow \,\uparrow ]$}&\multicolumn{3}{c|}{$[\uparrow\,\cdot\,\downarrow]\mplus[\uparrow\,\uparrow\,\uparrow]$}&\multicolumn{3}{c|}{$[\uparrow\, \cdot \,\downarrow ]\mplus[\rightarrow\, \rightarrow\, \rightarrow ]$}\\
 &\multicolumn{3}{c|}{$\Leftrightarrow$}&\multicolumn{3}{c|}{$\Leftrightarrow$}&\multicolumn{3}{c|}{$\Leftrightarrow$}&\multicolumn{3}{c|}{$\Leftrightarrow$}&\multicolumn{3}{c|}{$\Leftrightarrow$}\\
 &\multicolumn{3}{c|}{$[\leftarrow\,\cdot\,\rightarrow]$}&\multicolumn{3}{c|}{$[\uparrow\, \uparrow \,\uparrow ]$}&\multicolumn{3}{c|}{$[\rightarrow\, \rightarrow\, \rightarrow ]$}&\multicolumn{3}{c|}{$[\rightarrow\,\leftarrow\,\rightarrow]$}&\multicolumn{3}{c|}{$[\uparrow\, \uparrow \,\uparrow ]$}\\
&$\epsilon$&$D$&$R$&$\epsilon_\text{Res}$&$D$&$R$&$\epsilon_\text{Res}$&$D$&$R$&$\epsilon_\text{Res}$&$D$&$R$&$\epsilon_\text{Res}$&$D$&$R$\\\hline
$^{40}$Ca\textemdash$^{9}$Be\textemdash$^{40}$Ca&0.667&2.0&3.1&0.773&14.1&11.9&0.739&0.3&1.5&---&---&---&---&---&---\\\hline
$^{27}$Al\textemdash$^{9}$Be\textemdash$^{27}$Al&0.667&2.0&3.3&0.518&9.8&4.9&0.726&0.3&1.5&0.747&9.1&9.7&---&---&---\\\hline
$^{25}$Mg\textemdash$^{9}$Be\textemdash$^{25}$Mg&0.667&2.0&3.3&0.476&9.1&4.4&0.722&0.3&1.5&0.731&8.4&8.9&---&---&---\\\hline
$^{88}$Sr\textemdash$^{43}$Ca\textemdash$^{88}$Sr&0.667&2.0&2.7&0.322&7.0&2.1&0.699&0.3&1.2&0.676&5.6&5.0&---&---&---\\\hline
$^{40}$Ca\textemdash$^{27}$Al\textemdash$^{40}$Ca&---&---&---&0.170&5.3&1.1&0.658$^\dagger$&0.2&1.2&0.637&2.7&3.1&0.426&0.1&0.1\\\hline
$^{171}$Yb\textemdash$^{138}$Ba\textemdash$^{171}$Yb&---&---&---&0.091&4.6&0.5&---&---&---&---&---&---&0.221&0.1&0.03\\\hline
$^{27}$Al\textemdash$^{25}$Mg\textemdash$^{27}$Al&---&---&---&0.032&4.1&0.2&---&---&---&---&---&---&0.077&0.03&0.01\\\hline
\end{tabular}
\caption{Resonances (found at $\epsilon_\text{Res}$) in isotropic \threecsion\, crystals (--- indicates that no resonance exists), complementing Table~\ref{tab:crystal_comparison_three_cs_ions}. Listed here are the couplings characterized by the mode $[\uparrow\, \cdot \,\downarrow ]$, for which resonances exist only for crystals with the lighter ion in the center. Entries marked $^\dagger$ lie within $3\times10^{-3}$ of $\epsilon_\text{PT}$ and thus describe operating points in the immediate vicinity of the phase transition. The rates $R$ are calculated for transitions between the states $\ket{2_o,0_r}$ and $\ket{0_o,1_r}$ (degenerate case), or $\ket{1_o,1_r,0_q}$ and $\ket{0_o,0_r,1_q}$ (non-degenerate case), and are given in kHz. All values use $\circ$ as a reference species.}
\label{tab:crystal_comparison_three_cs_ions_2}
\end{table*}
Table~\ref{tab:crystal_comparison_three_cs_ions_2} documents resonances of the couplings involving $[\uparrow\,\cdot\,\downarrow]$, which exist exclusively for crystals with the lighter ion in the center. Since the central ion is at rest in $[\uparrow\,\cdot\,\downarrow]$, every such resonance condition combines the $\mu$-independent frequency of this mode with $\mu$-dependent partner frequencies, and a light central ion acts favourably on two counts. First, it extends the linear crystal range. The resonances of the first, third, and fourth coupling in Table~\ref{tab:crystal_comparison_three_cs_ions_2} (the sum mode is an axial mode) are located at large $\epsilon$ ($0.637$--$0.747$), which is reached only when the phase transition is sufficiently delayed (for the degenerate coupling this is the condition $\epsilon_\mathrm{PT}>2/3$ derived above). Second, it raises the frequencies of the center-dominated modes $[\uparrow\,\uparrow\,\uparrow]$ and $[\rightarrow\,\leftarrow\,\rightarrow]$. The resonances of the second and fifth coupling exist at small $\epsilon$ only on account of the high-lying mode $[\uparrow\,\uparrow\,\uparrow]$. A heavy central ion acts in the opposite direction on both counts, and indeed, for every crystal of our set with the heavier ion in the center, all five detunings retain a constant sign over the entire linear range. We note that the coupling ${[\uparrow\,\cdot\,\downarrow]\mplus[\rightarrow\,\leftarrow\,\rightarrow]\Leftrightarrow[\uparrow\,\uparrow\,\uparrow]}$ in $^{40}$Ca\textemdash$^{9}$Be\textemdash$^{40}$Ca carries the largest coupling rate of our survey, ${R=11.9}$ kHz. Its detuning, moreover, remains small (below $0.06\,\omega_z$) from the crossing at ${\epsilon_\text{Res}=0.773}$ all the way to the phase transition, providing a broad near-resonant window.\par
The coupling ${[\uparrow\, \cdot\, \downarrow]\mplus[\rightarrow\, \leftarrow\, \rightarrow]\Leftrightarrow[\uparrow\, \downarrow\, \uparrow]}$, with ${D=4.7}$, is deprived of a resonance, since ${\Omega_{[\uparrow\, \cdot\, \downarrow]}}>{\Omega_{[\uparrow\, \downarrow\,\uparrow]}}$. On the other hand, ${[\uparrow\,\cdot\,\downarrow]\mplus[\uparrow\,\downarrow\,\uparrow]\Leftrightarrow[\rightarrow\,\leftarrow\,\rightarrow]}$, with $D=4.7$, is permitted a resonance at ${\epsilon_\text{Res}=0.518}$ in homoionic crystals, and the experimental realization with $^{174}$Yb ions is reported in Refs.~\cite{Ding2018,Maslennikov2019}. The resonance is pushed ever closer to the phase transition point as $\mu$ increases: at ${\mu=2.05}$ ($^{43}$Ca\textemdash$^{88}$Sr\textemdash$^{43}$Ca) it survives only marginally, within $3\times10^{-3}$ of $\epsilon_\mathrm{PT}$, and for heavier central ions it is overtaken by the phase transition. The resonance condition in the related coupling ${[\uparrow\, \downarrow\, \uparrow]\mplus[\rightarrow \,\leftarrow \,\rightarrow]\Leftrightarrow[\uparrow\, \cdot\, \downarrow]}$ requires a fortuitous set of parameters to bring the mode frequencies into the correct relation, which does not happen in homoionic crystals, but for the shifts induced by some values of $\mu$, it works, as Table~\ref{tab:crystal_comparison_three_cs_ions} shows.\par
Axial-axial coupling is in principle possible, with ${D=9.5}$ for ${2[\rightarrow\, \leftarrow \,\rightarrow]\Leftrightarrow[\leftarrow\, \cdot\, \rightarrow]}$. However, the axial frequencies in any homoionic triionic linear crystal are in (irrational) ratios \cite{Marquet2003}, and so ${2\Omega_{[\rightarrow\, \leftarrow \,\rightarrow]}\neq\Omega_{[\leftarrow\, \cdot\, \rightarrow]}}$. Since these ratios do not depend on $\epsilon$, there is also no tunability. However, axial mode frequencies are $\mu$-dependent \cite{Kielpinski2000}, and there may be heterogeneous crystals that support axial-axial resonances [Fig.~\ref{fig:concept}(c)]. In fact, we find a near-resonance in an asymmetric heteroionic triionic crystal.

\subsection{\label{sec:evaltriionicasym}Mass-heteroionic triionic asymmetric crystal}
For asymmetric crystals \threeasion, the richness of the coupling landscape is already prefigured in the normal mode picture, as the radial eigenvectors do not, in general, retain a fixed sign pattern across the full $\epsilon$-range. For $\epsilon\to0$ the three radial modes separate into the nearly decoupled oscillation of the singular ion and the in-phase and out-of-phase motions of the identical pair. When $M_\bullet>M_\circ$, the singular-ion-dominated mode has the lowest radial secular frequency and evolves into the soft mode. At small $\epsilon$ its eigenvector is approximately localized on the singular ion, with sign pattern $[\uparrow\,\downarrow\,\downarrow]$. As $\epsilon$ increases, Coulomb-induced mixing changes its participation, and the displacement of the third ion passes through zero and reverses sign, giving the pattern $[\uparrow\,\downarrow\,\uparrow]$ near the phase transition. The extent of this mixing depends on the mass ratio (the sign change does not imply equal participation of the three ions). When $M_\bullet<M_\circ$, the soft mode instead has the sign pattern $[\uparrow\,\downarrow\,\uparrow]$ throughout the linear-crystal range.\par
The mode symbols in Table~\ref{tab:modesymbols} normally use the eigenvector signs at the smallest $\epsilon$. For the heavy-singular-ion soft mode, however, that initial symbol no longer describes the signs near the phase transition. We therefore use the composite label $[\uparrow\,\downarrow\,\downarrow]\rightsquigarrow[\uparrow\,\downarrow\,\uparrow]$ to indicate the change, and abbreviate it as $[\uparrow\,\downarrow\,\uparrow]^*$ in the resonance tables. All axial modes and the other radial modes retain their sign patterns throughout and require no such notation.\par
Symmetries lead to cancellations of contributions in the summation for $D$, Equation (\ref{eq:doqr}), often leading to $D=0$. Conversely, cancellations are incomplete in asymmetric crystals, which means $D\neq0$ for a larger range of couplings. This is seen in Table~\ref{tab:crystal_comparison_3asym_P1}, which summarizes the degenerate couplings found in isotropic \threeasion\, crystals. 
\begin{table*}
\centering
\scriptsize
\def\arraystretch{1.7}
\begin{tabular}{|c|c|c|c|c|c|c|c|c|c|c|c|c|}
\hline
 \multirow{2}{*}{Crystal}&\multicolumn{3}{c}{$2[\uparrow\,\downarrow\,\uparrow]\Leftrightarrow[\leftarrow\,\leftarrow\,\rightarrow]$}&\multicolumn{3}{|c}{$2[\uparrow\,\downarrow\,\uparrow]\Leftrightarrow[\rightarrow\,\leftarrow\,\rightarrow\,]$}&\multicolumn{3}{|c}{$2[\uparrow\,\downarrow\,\uparrow]\Leftrightarrow[\rightarrow\,\rightarrow\,\rightarrow]$}&\multicolumn{3}{|c|}{$2[\uparrow\,\downarrow\,\downarrow]\Leftrightarrow[\rightarrow\,\leftarrow\,\rightarrow]$}\\
 &$\epsilon_\text{Res}$&$D$&$R$&$\epsilon_\text{Res}$&$D$&$R$&$\epsilon_\text{Res}$&$D$&$R$&$\epsilon_\text{Res}$&$D$&$R$\\\hline
$^{9}$Be\textemdash$^{40}$Ca\textemdash$^{40}$Ca&0.514&5.6&6.4&0.407&2.5&1.2&0.581&0.7&2.0&0.482&1.8&0.9\\\hline
$^{9}$Be\textemdash$^{27}$Al\textemdash$^{27}$Al&0.516&5.6&7.1&0.443&1.4&1.0&0.579&0.6&1.9&0.546&1.6&1.1\\\hline
$^{9}$Be\textemdash$^{25}$Mg\textemdash$^{25}$Mg&0.516&5.6&7.2&0.449&1.1&0.8&0.579&0.6&1.9&0.557&1.6&1.2\\\hline
$^{43}$Ca\textemdash$^{88}$Sr\textemdash$^{88}$Sr&0.519&5.5&6.1&0.469&0.1&0.09&0.577&0.5&1.3&0.595&1.5&1.0\\\hline
$^{27}$Al\textemdash$^{40}$Ca\textemdash$^{40}$Ca&0.524&5.3&7.2&0.481&0.8&0.7&0.574&0.3&1.0&---&---&---\\\hline
$^{138}$Ba\textemdash$^{171}$Yb\textemdash$^{171}$Yb&0.525&5.0&5.7&0.483&0.9&0.7&0.570&0.2&0.5&---&---&---\\\hline
$^{25}$Mg\textemdash$^{27}$Al\textemdash$^{27}$Al&0.525&4.9&7.9&0.482&0.5&0.5&0.566&0.1&0.3&---&---&---\\\hline
&\multicolumn{3}{c}{$2[\uparrow\,\downarrow\,\uparrow]^*\Leftrightarrow[\leftarrow\,\rightarrow\,\rightarrow]$}&\multicolumn{3}{|c}{$2[\uparrow\,\downarrow\,\uparrow]^*\Leftrightarrow[\rightarrow\,\leftarrow\,\rightarrow\,]$}&\multicolumn{3}{|c}{$2[\uparrow\,\downarrow\,\uparrow]^*\Leftrightarrow[\rightarrow\,\rightarrow\,\rightarrow]$}&\multicolumn{3}{|c|}{$2[\uparrow\,\uparrow\,\downarrow]\Leftrightarrow[\rightarrow\,\leftarrow\,\rightarrow]$}\\
 $^{27}$Al\textemdash$^{25}$Mg\textemdash$^{25}$Mg&0.521&4.5&7.9&0.475&0.8&0.8&0.560&0.1&0.3&0.567&0.8&0.9\\\hline
 $^{171}$Yb\textemdash$^{138}$Ba\textemdash$^{138}$Ba&0.512&4.0&5.5&0.460&2.3&1.8&0.551&0.2&0.6&0.540&2.6&2.0\\\hline
 $^{40}$Ca\textemdash$^{27}$Al\textemdash$^{27}$Al&0.489&2.8&5.3&0.423&2.4&2.5&0.533&0.3&1.3&0.521&4.1&4.4\\\hline
 $^{88}$Sr\textemdash$^{43}$Ca\textemdash$^{43}$Ca&0.421&1.3&2.5&0.337&1.4&1.3&0.483&0.3&1.3&0.511&4.7&4.6\\\hline
 $^{25}$Mg\textemdash$^{9}$Be\textemdash$^{9}$Be&0.350&0.8&2.0&0.264&0.8&1.1&0.426&0.2&1.5&---&---&---\\\hline
 $^{27}$Al\textemdash$^{9}$Be\textemdash$^{9}$Be&0.332&0.7&1.8&0.247&0.8&1.0&0.412&0.2&1.4&---&---&---\\\hline
 $^{40}$Ca\textemdash$^{9}$Be\textemdash$^{9}$Be&0.251&0.4&1.1&0.176&0.5&0.6&0.342&0.1&1.1&---&---&---\\\hline
\end{tabular}
\caption{Resonances (found at $\epsilon_\text{Res}$) for degenerate couplings in isotropic \threeasion\, crystals (--- indicates that no resonance exists). The star $^*$ denotes the soft mode $[\uparrow\,\downarrow\,\downarrow]\rightsquigarrow[\uparrow\,\downarrow\,\uparrow]$, as discussed in the main text. The last column describes the other radial mode, whose symbol differs between the two mass orderings. The rates $R$ are calculated for transitions between states $\ket{2_o,0_r}$ and $\ket{0_o,1_r}$, and are given in kHz. All values use $\circ$ as a reference species.}
\label{tab:crystal_comparison_3asym_P1}
\end{table*}
As in the centrosymmetric case, degenerate couplings can have strong rates across crystal types. The coupling of the soft mode to the intermediate axial mode, in the first column of Table~\ref{tab:crystal_comparison_3asym_P1}, reaches rates between $5.3$ and $7.9$\,kHz for the species combinations with the smallest mass contrasts, but weakens as the singular ion becomes much heavier than the pair. Couplings to the axial COM-derived mode are generally weaker in $D$, although their rates can still reach $2$\,kHz. The last column shows that degenerate coupling of the middle-frequency radial mode to the highest-frequency axial mode is resonant for some, but not all, species combinations.\par
The richness and complexity of the coupling landscape in the asymmetric case is also borne out by Table~\ref{tab:crystal_comparison_3asym_P2}, which documents couplings that connect two radial modes via one axial mode.
\begin{table*}
\centering
\scriptsize
\def\arraystretch{1.5}
\makebox[\textwidth]{\begin{tabular}{|c|c|c|c|c|c|c|c|c|c|c|c|c|c|c|c|}
\hline
 \multirow{4}{*}{Crystal}&\multicolumn{3}{c}{$[\uparrow\,\downarrow\,\uparrow]$ $\big([\uparrow\,\downarrow\,\downarrow] \big)\mplus[\rightarrow\,\leftarrow\,\rightarrow]$}&\multicolumn{3}{|c}{$[\uparrow\,\downarrow\,\uparrow]$ $\big([\uparrow\,\downarrow\,\downarrow]\big)\mplus[\leftarrow\,\leftarrow\,\rightarrow]$}&\multicolumn{3}{|c|}{$[\uparrow\,\downarrow\,\uparrow]$ $\big([\uparrow\,\downarrow\,\downarrow]\big)\mplus[\rightarrow\,\rightarrow\,\rightarrow]$}&\multicolumn{3}{|c|}{$[\uparrow\,\downarrow\,\uparrow]\mplus[\rightarrow\,\rightarrow\,\rightarrow]$}\\
 &\multicolumn{3}{c}{$\Leftrightarrow$}&\multicolumn{3}{|c}{$\Leftrightarrow$}&\multicolumn{3}{|c|}{$\Leftrightarrow$}&\multicolumn{3}{|c|}{$\Leftrightarrow$}\\
 &\multicolumn{3}{c|}{$[\uparrow\,\uparrow\,\uparrow]$}&\multicolumn{3}{|c}{$[\uparrow\,\uparrow\,\uparrow]$}&\multicolumn{3}{|c|}{$[\uparrow\,\uparrow\,\uparrow]$}&\multicolumn{3}{|c|}{$[\uparrow\,\downarrow\,\downarrow]$}\\
 &$\epsilon_\text{Res}$&$D$&$R$&$\epsilon_\text{Res}$&$D$&$R$&$\epsilon_\text{Res}$&$D$&$R$&$\epsilon_\text{Res}$&$D$&$R$\\\hline
 \multirow{2}{*}{$^{9}$Be\textemdash$^{40}$Ca\textemdash$^{40}$Ca}&---&---&---&---&---&---&---&---&---&0.607&0.1&0.5\\
 &(---)&(---)&(---)&(---)&(---)&(---)&(---)&(---)&(---)&&&\\\hline
\multirow{2}{*}{$^{9}$Be\textemdash$^{27}$Al\textemdash$^{27}$Al}&---&---&---&---&---&---&---&---&---&0.604&0.1&0.5\\
&(---)&(---)&(---)&(---)&(---)&(---)&(---)&(---)&(---)&&&\\\hline
\multirow{2}{*}{$^{9}$Be\textemdash$^{25}$Mg\textemdash$^{25}$Mg}&---&---&---&---&---&---&---&---&---&0.603&0.1&0.5\\
&(0.561)&(4.4)&(2.6)&(---)&(---)&(---)&(---)&(---)&(---)&&&\\\hline
\multirow{3}{*}{$^{43}$Ca\textemdash$^{88}$Sr\textemdash$^{88}$Sr}&0.447&4.9&2.6&---&---&---&---&---&---&\multirow{2}{*}{0.599}&\multirow{2}{*}{0.1}&\multirow{2}{*}{0.4}\\
&0.600&5.1&7.8&---&---&---&---&---&---&&&\\
&(0.370)&(3.2)&(1.2)&(0.493)&(0.8)&(0.5)&(---)&(---)&(---)&&&\\\hline
\multirow{3}{*}{$^{27}$Al\textemdash$^{40}$Ca\textemdash$^{40}$Ca}&\multirow{2}{*}{0.201}&\multirow{2}{*}{3.5}&\multirow{2}{*}{0.9}&0.283&1.0&0.4&---&---&---&\multirow{2}{*}{0.592}&\multirow{2}{*}{0.1}&\multirow{2}{*}{0.3}\\
&&&&0.597&0.6&1.8&---&---&---&&&\\
&(0.187)&(2.3)&(0.6)&(0.245)&(1.1)&(0.4)&(0.426)&(0.1)&(0.1)&&&\\\hline
\multirow{3}{*}{$^{138}$Ba\textemdash$^{171}$Yb\textemdash$^{171}$Yb}&\multirow{2}{*}{0.100}&\multirow{2}{*}{2.9}&\multirow{2}{*}{0.3}&\multirow{2}{*}{0.138}&\multirow{2}{*}{1.1}&\multirow{2}{*}{0.2}&0.475&0.06&0.07&\multirow{2}{*}{0.587}&\multirow{2}{*}{0.1}&\multirow{2}{*}{0.2}\\
&&&&&&&0.299&0.1&0.04&&&\\
&(0.096)&(1.9)&(0.2)&(0.129)&(1.1)&(0.2)&(0.222)&(0.1)&(0.03)&&&\\\hline
\multirow{3}{*}{$^{25}$Mg\textemdash$^{27}$Al\textemdash$^{27}$Al}&\multirow{2}{*}{0.033}&\multirow{2}{*}{2.5}&\multirow{2}{*}{0.1}&\multirow{2}{*}{0.046}&\multirow{2}{*}{1.2}&\multirow{2}{*}{0.1}&0.539&0.01&0.02&\multirow{2}{*}{0.585}&\multirow{2}{*}{0.02}&\multirow{2}{*}{0.1}\\
&&&&&&&0.083&0.03&0.006&&&\\
&(0.033)&(1.6)&(0.09)&(0.045)&(1.1)&(0.09)&(0.077)&(0.02)&(0.004)&&&\\\hline
\multirow{4}{*}{}&\multicolumn{3}{c}{$[\uparrow\,\downarrow\,\uparrow]^*\mplus[\rightarrow\,\leftarrow\,\rightarrow]$}&\multicolumn{3}{|c}{$[\uparrow\,\downarrow\,\uparrow]^*\mplus[\leftarrow\,\rightarrow\,\rightarrow]$}&\multicolumn{3}{|c|}{$[\uparrow\,\downarrow\,\uparrow]^*\mplus[\rightarrow\,\rightarrow\,\rightarrow]$}&\multicolumn{3}{|c|}{}\\
 &\multicolumn{3}{c}{$\Leftrightarrow$}&\multicolumn{3}{|c}{$\Leftrightarrow$}&\multicolumn{3}{|c|}{$\Leftrightarrow$}&\multicolumn{3}{|c|}{}\\
 &\multicolumn{3}{c|}{$[\uparrow\,\uparrow\,\uparrow]$ \big($[\uparrow\,\uparrow\,\downarrow]$\big)}&\multicolumn{3}{|c}{$[\uparrow\,\uparrow\,\uparrow]$ \big($[\uparrow\,\uparrow\,\downarrow]$\big)}&\multicolumn{3}{|c|}{$[\uparrow\,\uparrow\,\uparrow]$ \big($[\uparrow\,\uparrow\,\downarrow]$\big)}&\multicolumn{3}{|c|}{}\\
 \multirow{3}{*}{$^{27}$Al\textemdash$^{25}$Mg\textemdash$^{25}$Mg}&\multirow{2}{*}{0.031}&\multirow{2}{*}{1.4}&\multirow{2}{*}{0.08}&\multirow{2}{*}{0.044}&\multirow{2}{*}{1.0}&\multirow{2}{*}{0.1}&0.540&0.01&0.02&\multirow{2}{*}{---}&\multirow{2}{*}{---}&\multirow{2}{*}{---}\\
 &&&&&&&0.077&0.02&0.005&&&\\
 &\multirow{2}{*}{(0.031)}&\multirow{2}{*}{(2.1)}&\multirow{2}{*}{(0.1)}&\multirow{2}{*}{(0.043)}&\multirow{2}{*}{(1.2)}&\multirow{2}{*}{(0.1)}&(0.072)&(0.03)&(0.006)&&&\\
 &&&&&&&(0.581)$^\dagger$&(0.01)&(0.09)&&&\\\hline
 \multirow{3}{*}{$^{171}$Yb\textemdash$^{138}$Ba\textemdash$^{138}$Ba}&\multirow{2}{*}{0.082}&\multirow{2}{*}{1.2}&\multirow{2}{*}{0.2}&\multirow{2}{*}{0.12}&\multirow{2}{*}{0.9}&\multirow{2}{*}{0.2}&0.519&0.04&0.07&\multirow{2}{*}{---}&\multirow{2}{*}{---}&\multirow{2}{*}{---}\\
 &&&&&&&0.218&0.1&0.03&&&\\
 &(0.080)&(1.9)&(0.2)&(0.113)&(1.2)&(0.2)&(0.181)&(0.1)&(0.03)&&&\\\hline
 \multirow{3}{*}{$^{40}$Ca\textemdash$^{27}$Al\textemdash$^{27}$Al}&0.140&1.1&0.3&0.215&0.9&0.5&---&---&---&---&---&---\\
 &\multirow{2}{*}{(0.133)}&\multirow{2}{*}{(1.6)}&\multirow{2}{*}{(0.5)}&\multirow{2}{*}{(0.192)}&\multirow{2}{*}{(1.1)}&\multirow{2}{*}{(0.6)}&(0.558)$^{\dagger\ddagger}$&(0.1)&(0.6)&&&\\
 &&&&&&&(0.299)&(0.1)&(0.1)&&&\\\hline
\multirow{3}{*}{$^{88}$Sr\textemdash$^{43}$Ca\textemdash$^{43}$Ca}&\multirow{2}{*}{0.226}&\multirow{2}{*}{0.9}&\multirow{2}{*}{0.5}&0.392&0.7&1.0&\multirow{2}{*}{---}&\multirow{2}{*}{---}&\multirow{2}{*}{---}&\multirow{2}{*}{---}&\multirow{2}{*}{---}&\multirow{2}{*}{---}\\
&&&&0.501&0.7&2.0&&&&&&\\
&(0.208)&(1.2)&(0.6)&(0.306)&(1.0)&(1.0)&(---)&(---)&(---)&&&\\\hline
 \multirow{2}{*}{$^{25}$Mg\textemdash$^{9}$Be\textemdash$^{9}$Be}&0.289&0.7&0.9&---&---&---&---&---&---&---&---&---\\
 &(0.259)&(1.0)&(1.0)&(0.394)&(0.9)&(2.4)&(---)&(---)&(---)&&&\\\hline
 \multirow{3}{*}{$^{27}$Al\textemdash$^{9}$Be\textemdash$^{9}$Be}&0.303&0.7&0.9&---&---&---&---&---&---&---&---&---\\
 &(0.270)&(0.9)&(1.0)&(0.424)&(0.9)&(3.5)&(---)&(---)&(---)&&&\\
 &&&&(0.445)&(1.0)&(5.4)&&&&&&\\\hline
 \multirow{2}{*}{$^{40}$Ca\textemdash$^{9}$Be\textemdash$^{9}$Be}&---&---&---&---&---&---&---&---&---&---&---&---\\
 &(0.316)&(0.7)&(1.3)&(---)&(---)&(---)&(---)&(---)&(---)&&&\\\hline
\end{tabular}
}
\caption{Resonances (found at $\epsilon_\text{Res}$) in isotropic \threeasion\, crystals for couplings of one radial and one axial mode to another radial mode (--- indicates no resonance). Parenthesized entries correspond to parenthesized mode labels; the remaining labels apply to both. The star $^*$ denotes the soft mode $[\uparrow\,\downarrow\,\downarrow]\rightsquigarrow[\uparrow\,\downarrow\,\uparrow]$, as discussed in the main text. Rates $R$ in kHz refer to transitions between $\ket{1_o,1_r,0_q}$ and $\ket{0_o,0_r,1_q}$, with $\circ$ as reference species. Where two resonances exist, both are listed. Entries marked $^\dagger$ lie within $3\times10^{-3}$ of $\epsilon_\text{PT}$ and thus describe operating points in the immediate vicinity of the phase transition. The entry additionally marked $^\ddagger$ lies within $10^{-3}$ of $\epsilon_\text{PT}$, beyond the standard sampled range (resolved by extending the sampling closer to the phase transition, and its rate is quoted at the interpolated crossing; see Appendix~\ref{app:res}).}
\label{tab:crystal_comparison_3asym_P2}
\end{table*}
Several couplings in Table~\ref{tab:crystal_comparison_3asym_P2} have two resonances for the same crystal. For example, in $^{43}$Ca\textemdash$^{88}$Sr\textemdash$^{88}$Sr the soft radial mode and the highest-frequency axial mode couple to the radial in-phase mode at both $\epsilon_\text{Res}=0.447$ and $\epsilon_\text{Res}=0.600$. In $^{27}$Al\textemdash$^{9}$Be\textemdash$^{9}$Be, the soft radial mode and the axial mode $[\leftarrow\,\rightarrow\,\rightarrow]$ couple to $[\uparrow\,\uparrow\,\downarrow]$ at two closely spaced crossings, $\epsilon_\text{Res}=0.424$ and $\epsilon_\text{Res}=0.445$, the latter reaching $R=5.4$\,kHz. Notably, the two largest rates of Table~\ref{tab:crystal_comparison_3asym_P2} --- this one and the $7.8$\,kHz of $^{43}$Ca\textemdash$^{88}$Sr\textemdash$^{88}$Sr --- both occur at the second crossing of a double resonance. Other entries show that changing the mass ratio can introduce or remove crossings altogether. These double resonances arise just as in the diionic case, although here, no exact boundary degeneracy forces the detuning to vanish at the phase transitio (for three homoionic ions the radial in-phase mode reaches $\epsilon_\text{PT}$ at $\Omega_{[\uparrow\,\uparrow\,\uparrow]}\approx1.55\,\omega_z>\omega_z=\Omega_{[\rightarrow\,\rightarrow\,\rightarrow]}$). The second resonance marked $^\ddagger$ in Table~\ref{tab:crystal_comparison_3asym_P2} lies within $10^{-3}$ of $\epsilon_\text{PT}$ and was resolved by extending the sampling closer to the phase transition (Appendix~\ref{app:res}).\par
Table~\ref{tab:crystal_comparison_3asym_P3} presents the complementary processes in which two radial modes couple to an axial mode. Their strengths also depend substantially on the species composition: for example, the first coupling has $D=4.7$ and $R=7.0$\,kHz for $^{25}$Mg\textemdash$^{27}$Al\textemdash$^{27}$Al, but $D=0.4$ and $R=0.6$\,kHz for $^{88}$Sr\textemdash$^{43}$Ca\textemdash$^{43}$Ca.\par
Particularly noteworthy is a near-resonance for pure axial-axial mode coupling, namely ${[\rightarrow\,\rightarrow\,\rightarrow]\mplus[\leftarrow\,\rightarrow\,\rightarrow]\Leftrightarrow[\rightarrow\,\leftarrow\,\rightarrow]}$ in $^{88}$Sr\textemdash$^{43}$Ca\textemdash$^{43}$Ca, shown in Table~\ref{tab:crystal_comparison_3asym_P3}.
\begin{table*}
\centering
\scriptsize
\def\arraystretch{1.5}
\makebox[\textwidth]{\begin{tabular}{|c|c|c|c|c|c|c|c|c|c|c|c|c||c|c|c|}
\hline
 \multirow{4}{*}{Crystal}&\multicolumn{3}{c}{$[\uparrow\,\downarrow\,\uparrow]\mplus[\uparrow\,\downarrow\,\downarrow]$}&\multicolumn{3}{|c}{$[\uparrow\,\downarrow\,\uparrow]\mplus[\uparrow\,\uparrow\,\uparrow]$}&\multicolumn{3}{|c|}{$[\uparrow\,\downarrow\,\uparrow]\mplus[\uparrow\,\downarrow\,\downarrow]$}&\multicolumn{3}{|c||}{$[\uparrow\,\downarrow\,\uparrow]\mplus[\uparrow\,\uparrow\,\uparrow]$}&\multicolumn{3}{|c|}{$[\rightarrow\,\rightarrow\,\rightarrow]\mplus[\leftarrow\,\rightarrow\,\rightarrow]$}\\
 &\multicolumn{3}{c}{$\Leftrightarrow$}&\multicolumn{3}{|c}{$\Leftrightarrow$}&\multicolumn{3}{|c|}{$\Leftrightarrow$}&\multicolumn{3}{|c||}{$\Leftrightarrow$}&\multicolumn{3}{|c|}{$\Leftrightarrow$}\\
 &\multicolumn{3}{c}{$[\rightarrow\,\leftarrow\,\rightarrow]$}&\multicolumn{3}{|c}{$[\rightarrow\,\leftarrow\,\rightarrow]$}&\multicolumn{3}{|c|}{$[\leftarrow\,\leftarrow\,\rightarrow]$}&\multicolumn{3}{|c||}{$[\leftarrow\,\leftarrow\,\rightarrow]$}&\multicolumn{3}{|c|}{$[\rightarrow\,\leftarrow\,\rightarrow]$}\\
 &$\epsilon_\text{Res}$&$D$&$R$&$\epsilon_\text{Res}$&$D$&$R$&$\epsilon_\text{Res}$&$D$&$R$&$\epsilon_\text{Res}$&$D$&$R$&$\epsilon_\text{Res}$&$D$&$R$\\\hline
 $^{9}$Be\textemdash$^{40}$Ca\textemdash$^{40}$Ca&0.437&2.7&2.0&---&---&---&0.570&1.5&2.7&---&---&---&---&---&---\\\hline
$^{9}$Be\textemdash$^{27}$Al\textemdash$^{27}$Al&0.482&2.7&2.7&---&---&---&0.571&1.4&2.7&---&---&---&---&---&---\\\hline
$^{9}$Be\textemdash$^{25}$Mg\textemdash$^{25}$Mg&0.490&2.8&2.9&---&---&---&0.572&1.3&2.6&---&---&---&---&---&---\\\hline
$^{43}$Ca\textemdash$^{88}$Sr\textemdash$^{88}$Sr&0.514&3.0&3.0&---&---&---&0.574&1.0&1.6&---&---&---&---&---&---\\\hline
$^{27}$Al\textemdash$^{40}$Ca\textemdash$^{40}$Ca&0.528&3.6&4.6&0.586&3.7&6.4&0.577&0.4&0.8&---&---&---&---&---&---\\\hline
$^{138}$Ba\textemdash$^{171}$Yb\textemdash$^{171}$Yb&0.529&4.1&4.4&0.564&2.6&3.1&0.576&0.04&0.07&---&---&---&---&---&---\\\hline
$^{25}$Mg\textemdash$^{27}$Al\textemdash$^{27}$Al&0.524&4.7&7.0&0.549&1.0&1.6&0.571&0.1&0.2&0.588$^\dagger$&0.2&0.8&---&---&---\\\hline
\multirow{4}{*}{}&\multicolumn{3}{c}{$[\uparrow\,\downarrow\,\uparrow]^*\mplus[\uparrow\,\uparrow\,\downarrow]$}&\multicolumn{3}{|c}{$[\uparrow\,\downarrow\,\uparrow]^*\mplus[\uparrow\,\uparrow\,\uparrow]$}&\multicolumn{3}{|c|}{$[\uparrow\,\downarrow\,\uparrow]^*\mplus[\uparrow\,\uparrow\,\downarrow]$}&\multicolumn{3}{|c||}{$[\uparrow\,\downarrow\,\uparrow]^*\mplus[\uparrow\,\uparrow\,\uparrow]$}&\multicolumn{3}{|c|}{}\\
 &\multicolumn{3}{c}{$\Leftrightarrow$}&\multicolumn{3}{|c}{$\Leftrightarrow$}&\multicolumn{3}{|c|}{$\Leftrightarrow$}&\multicolumn{3}{|c||}{$\Leftrightarrow$}&\multicolumn{3}{|c|}{}\\
 &\multicolumn{3}{c}{$[\rightarrow\,\leftarrow\,\rightarrow]$}&\multicolumn{3}{|c}{$[\rightarrow\,\leftarrow\,\rightarrow]$}&\multicolumn{3}{|c|}{$[\leftarrow\,\rightarrow\,\rightarrow]$}&\multicolumn{3}{|c||}{$[\leftarrow\,\rightarrow\,\rightarrow]$}&\multicolumn{3}{|c|}{}\\
 $^{27}$Al\textemdash$^{25}$Mg\textemdash$^{25}$Mg&0.509&4.4&6.7&0.538&0.8&1.3&0.561&0.2&0.5&0.580$^\dagger$&0.2&0.7&---&---&---\\\hline
 $^{171}$Yb\textemdash$^{138}$Ba\textemdash$^{138}$Ba&0.493&3.1&3.6&0.529&1.5&1.8&0.549&0.7&1.5&0.573$^\dagger$&0.4&1.6&---&---&---\\\hline
 $^{40}$Ca\textemdash$^{27}$Al\textemdash$^{27}$Al&0.471&1.0&1.6&0.514&1.6&2.7&0.533&1.2&3.7&---&---&---&---&---&---\\\hline
$^{88}$Sr\textemdash$^{43}$Ca\textemdash$^{43}$Ca&0.435&0.4&0.6&0.478&1.2&2.2&0.502&1.3&4.6&---&---&---&$<\epsilon_\text{PT}$&0.3&0.4\\\hline
 $^{25}$Mg\textemdash$^{9}$Be\textemdash$^{9}$Be&0.408&0.6&1.3&0.445&0.9&2.7&---&---&---&---&---&---&---&---&---\\\hline
 $^{27}$Al\textemdash$^{9}$Be\textemdash$^{9}$Be&0.401&0.6&1.4&0.436&0.9&2.8&---&---&---&---&---&---&---&---&---\\\hline
 $^{40}$Ca\textemdash$^{9}$Be\textemdash$^{9}$Be&0.372&0.6&2.1&---&---&---&---&---&---&---&---&---&---&---&---\\\hline
\end{tabular}
}
\caption{Resonances (found at $\epsilon_\text{Res}$) in isotropic \threeasion\, crystals for non-degenerate couplings, where two radial modes couple to one axial mode, or where three axial modes are coupled (--- indicates that no resonance exists). The axial-axial entry is a near-resonance throughout the linear-crystal range, as discussed in the main text. The star $^*$ denotes the soft mode $[\uparrow\,\downarrow\,\downarrow]\rightsquigarrow[\uparrow\,\downarrow\,\uparrow]$, as discussed in the main text. Entries marked $^\dagger$ lie within $3\times10^{-3}$ of $\epsilon_\text{PT}$ and thus describe operating points in the immediate vicinity of the phase transition. The rates $R$ are calculated for transitions between states $\ket{1_o,1_r,0_q}$ and $\ket{0_o,0_r,1_q}$, and are given in kHz. All values use $\circ$ as a reference species.}
\label{tab:crystal_comparison_3asym_P3}
\end{table*}
For this axial-axial coupling, the mode frequencies $\Omega/2\pi$ are approximately $0.837$, $1.494$, and $2.331$\,MHz, in the order given above, with exact detuning 
$(\Omega_{[\rightarrow\,\rightarrow\,\rightarrow]}+\Omega_{[\leftarrow\,\rightarrow\,\rightarrow]}-\Omega_{[\rightarrow\,\leftarrow\,\rightarrow]})/\omega_z=8.49\times10^{-5}$, or $2\pi\times85$\,Hz for $\omega_z=2\pi\times1\,$MHz (exact resonance occurs at a mass ratio $\mu^*=2.0466713$). The coupling coefficient is $D=0.252$ and the resonant rate defined by Eq.~(\ref{eq:coupratefinal}) is $368$\,Hz for transitions between $\ket{1_o,1_r,0_q}$ and $\ket{0_o,0_r,1_q}$. Thus the residual detuning is smaller than the resonant splitting, and in an isolated two-state approximation it permits a maximum transfer probability of about $95\%$\,\footnote{For a coherently coupled two-state system, Rabi's formula gives the maximum transfer probability $P_\text{max}=R^2/[R^2+(\delta/2\pi)^2]$, where $R$ is the resonant splitting in frequency units and $\delta$ is the angular-frequency detuning; see C.~Cohen-Tannoudji, B.~Diu, and F.~Laloë, \emph{Quantum Mechanics} (Wiley, New York, 1977), Vol.~1, Chap.~IV, Sec.~C-3, Eq.~(C-32). Using $R=368$\,Hz and $\delta/2\pi=85$\,Hz gives $P_\text{max}\approx0.95$.}. The coupling is therefore effectively resonant, as the detuning lies well within the linewidth set by the coupling itself ($\delta/2\pi\approx0.23R$), and an order of magnitude below the cutoff of the near-resonance search that identifies it (Appendix~\ref{app:res}). For applications based on repeated phonon exchange, such as sympathetic cooling, the detuning merely reduces the exchange rate, whereas for one-shot state transfer $P_\text{max}$ is the fidelity ceiling. At fixed $\omega_z$, the axial frequencies and their detuning are independent of $\epsilon$, so this near-resonant coupling remains effectively on throughout the linear-crystal range, without the need to tune $\epsilon$ to a particular value (conversely, varying $\epsilon$ cannot bring it to exact resonance).
\section{\label{sec:summary}Summary and outlook}
Our results show that mass heterogeneity changes both which mode couplings can occur and how strong they are. In the small linear crystals studied here, asymmetry enables coupling types suppressed in homogeneous or symmetric crystals, including couplings involving the COM-derived axial mode. A particularly striking case is the axial-axial near-resonance in $^{88}$Sr\textemdash$^{43}$Ca\textemdash$^{43}$Ca. The coupling rates also depend strongly on species composition and are typically in the few-kHz range. \par
Nonlinear sympathetic cooling also depends on the direction of phonon exchange. For a degenerate coupling $2o\Leftrightarrow r$, phonons in $r$ can be converted into pairs of phonons in $o$, allowing mode $r$ to be cooled through $o$. The reverse process removes phonons from $o$ only in pairs, so that the parity of the phonon number in $o$ is conserved, and an odd initial occupation leaves one phonon behind. A cooling scheme therefore needs to account for which mode is cooled and for the relevant phonon-number parity. Nonlinear coupling may here be combined with resonant {\it linear} coupling, which mediates single-phonon exchange. Such couplings can be implemented with electrical or optical fields \cite{Hou2024} or by tuning the trap to a linear resonance \cite{Fabrikant2024}.\par
The coupling Hamiltonian~Eq.~(\ref{eqn:Hcoup1}) and the third-order mode coupling tensor~Eq.~(\ref{eq:doqr}) are the central theoretical results. The calculations here focus on di- and triionic linear crystals with mass heterogeneity, whereas the formulation applies to heteroionic crystals of general configuration and, with the appropriate coupling tensor, to other sources of third-order anharmonicity. Trap anharmonicities and externally imposed third-order potentials, for example, contribute to the tensor but do not change the coupling decomposition~Eq.~(\ref{eqn:Hcoup1}). This provides a starting point for further studies of larger crystals, additional species, charge heterogeneity, and general three-dimensional crystals. These directions address different systems and applications. For example, charge heterogeneity is relevant to highly charged ions, while larger crystals are of interest for trapped-ion quantum computing. A systematic treatment of off-resonant effects beyond the axial near-resonance discussed here, as well as of trap anisotropy $\alpha$, would also extend the present study. While the relative importance of these directions depends on specific applications, the general path is broader, for mapping intrinsic resonances is useful both for deliberately employing mode coupling and for avoiding unwanted energy exchange.\par

\begin{acknowledgments}
I would like to thank Markus Duwe and Piet Schmidt for their time, knowledge, and input to the present work.\par
This project has been supported by the German Federal Ministry of Education and Research within the funding program „Quantentechnologien – von den Grundlagen zum Markt“, contract number 13N16126.\par
This project has been funded by the State of Lower Saxony, Hannover, Germany, through Niedersächsisches Vorab.

\end{acknowledgments}

\appendix

\section{\label{app:determination}Determination of equilibrium positions, normal modes, and coupling coefficients}
For numerical simulations it makes sense to use $L$-scaled coordinates, $u_{mi}\coloneqq x_{mi}/L$, in which case the potential is written as
\begin{equation}
    V(\pmb{u})=\frac{M\omega_z^2L^2}{2}\left(\pmb{u}^\text{T}\Xi\pmb{u}+\sum_{\substack{m,n=1\\m\neq n}}^N\frac{\rho_m\rho_n}{U^{(mn)}}\right)\,,
\end{equation}
with $U^{(mn)}\coloneqq\sqrt{\sum_{i\in\{x,y,z\}}\left[u_{mi}-u_{ni}\right]^2}$. Here we have also introduced $\Xi\equiv\mathbb{M}\mathbb{W}$, whose entries are fully expressed in terms of control parameters $\epsilon$ and $\alpha\coloneqq(\omega_d^2-\omega_x^2)/\omega_z^2$: for the reference species, $\Xi_x=\epsilon^{-2}-\alpha$, $\Xi_y=\epsilon^{-2}-(1-\alpha)$, and $\Xi_z=1$, as well as those for the $m^\text{th}$ species, $\Xi_{m,x}=\mu^{-1}\epsilon^{-2}-\alpha$, $\Xi_{m,y}=\mu^{-1}\epsilon^{-2}-(1-\alpha)$, and $\Xi_{m,z}=1$. The latter entries assume singly charged ions ($\rho_m=1$), as is the case for all crystals considered in this work. For general charges they read $\Xi_{m,x}=\rho^2\mu^{-1}\epsilon^{-2}-\rho\alpha$, $\Xi_{m,y}=\rho^2\mu^{-1}\epsilon^{-2}-\rho(1-\alpha)$, and $\Xi_{m,z}=\rho$. Minimization of this potential yields $L$-scaled equilibrium coordinates, which are already tabulated for homoionic crystals in \cite{James1998}, and which can also be used for mass-heterogeneous crystals. To define the linear crystal (and hence the control range) we determine two points. First, the phase transition point $\epsilon_\text{PT}$, at which the lowest transverse eigenvalue of $\mathbb{B}$ (the so-called soft mode) vanishes. This eigenvalue is positive while the linear crystal is stable, and negative beyond, so $\epsilon_\text{PT}$ is found by bisecting on its sign over the interval $0.01\leq\epsilon\leq1.01$ down to a bracket width of $10^{-5}$ (the lower bound keeps the search away from the $\epsilon^{-2}$ divergence at $\epsilon=0$, while the upper bound comfortably exceeds all phase transition points encountered). Second, and independently, the breakout point $\epsilon_\text{BO}$, the smallest $\epsilon$ at which a radially displaced (zigzag) equilibrium is found. Locating this point requires care. By transverse symmetry of the potential, the linear crystal remains an exact stationary point at every $\epsilon$, and beyond $\epsilon_\text{PT}$ it merely turns from a minimum into a saddle, with its gradient still exactly zero. An unseeded local minimization started at (or near) the linear configuration therefore experiences no force toward the symmetry-broken minima and may falsely report the linear crystal as the equilibrium. Conversely, below $\epsilon_\text{PT}$ an under-converged minimization may report a small, spurious transverse displacement. We therefore seed gradient-based minimizations with explicit transverse displacements of several amplitudes (between $10^{-2}$ and $1$ in $L$-scaled units), directed along the dominant transverse axis of the soft mode (with alternative seeding directions where necessary), and accept a candidate only if its gradient norm is below $10^{-5}$, its transverse displacement exceeds $10^{-4}$ (well above numerical noise, well below the smallest seed amplitude), and the axial ion order is preserved. The smallest $\epsilon$ with an accepted displaced minimum is bracketed by a scan of step size $10^{-2}$ and refined by bisection to a bracket width of $10^{-4}$. For all crystals studied, $\epsilon_\text{BO}$ and $\epsilon_\text{PT}$ agree within these tolerances (for a single crystal/reference-species combination the seeded search returned no accepted displaced state, and the soft-mode criterion alone was used). This independent double determination is a valuable safeguard against the numerical artifacts one is likely to encounter in studies of Coulomb crystals, and we recommend it as general practice. Moreover, the two points need not coincide in general, since a nonlinear crystal configuration may be possible even in the range where the linear configuration is stable, in which case a persistent discrepancy indicates physical effects rather than a numerical error. \par
Normal modes of the crystals are obtained by diagonalization of $\mathbb{B}$, whose entries are
\begin{equation}
    B_{mi,nj}=\Xi^{(2)}_{m,n}\frac{1}{M\omega_z^2}\left.\frac{\partial^2 V}{\partial x_{mi}\partial x_{nj}}\right|_0\,,
\end{equation}
where $\Xi^{(2)}_{m,n}=1$ when $m,n$ both indicate reference ions; $\Xi^{(2)}_{m,n}=\mu^{-\frac{1}{2}}$ when either $m$ or $n$, but not both, indicates a co-species ion; $\Xi^{(2)}_{m,n}=\mu^{-1}$ when $m,n$ both indicate co-species ions. The second-order derivatives are evaluated with the help of $L$-scaled variables,
\begin{widetext}
\begin{equation}
    \frac{\partial^2 V}{\partial x_{mi}\partial x_{nj}}=M\omega_z^2\left(\Xi_{m,i}\delta_{mn}\delta_{ij}-\sum_{\substack{q=1\\q\neq m}}^N\frac{\rho_m\rho_q(\delta_{mn}-\delta_{qn})}{\left[U^{(mq)}\right]^3}\left(\delta_{ij}-3\frac{U_i^{(mq)}U_j^{(mq)}}{\left[U^{(mq)}\right]^2}\right)\right)\,.
\end{equation}
\end{widetext}
Since the linear crystal lies along the $z$ axis, $\mathbb{B}$ is block diagonal in the spatial axes, and the $x$, $y$, and $z$ blocks are diagonalized separately. The spectrum is sampled on a uniform grid in $\epsilon$ with step size $10^{-4}$, from $0.01$ up to $\epsilon_\text{PT}-10^{-3}$. Since eigenvalues cross each other various times in this range, mode tracking is implemented. The eigenvectors at the smallest $\epsilon$ define the modes, and at every subsequent grid point the eigenvectors are matched, within each block, to those of the previous grid point by maximizing the total absolute overlap (with overall signs fixed for continuity), so that every mode branch is continuous across the whole scan. The mode symbols used throughout this paper encode the eigenvector sign patterns of the tracked modes at the smallest $\epsilon$. \par
The coupling coefficients are likewise calculated as
\begin{equation}
        C_{mi,nj,pk}\coloneqq\Xi^{(3)}_{m,n,p}\frac{L}{M\omega_z^2}\left.\frac{\partial^3 V}{\partial x_{mi}\partial x_{nj}\partial x_{pk}}\right|_0\,,
\end{equation}
where $\Xi^{(3)}_{m,n,p}=1$ when $m,n,p$ all indicate reference ions; $\Xi^{(3)}_{m,n,p}=\mu^{-\frac{1}{2}}$ when one, and only one, index indicates a co-species ion; $\Xi^{(3)}_{m,n,p}=\mu^{-1}$ when two, and only two, indices indicate co-species ions; $\Xi^{(3)}_{m,n,p}=\mu^{-\frac{3}{2}}$ when all three indices indicate co-species ions. The third-order derivatives are, again, evaluated using $L$-scaled variables,
\begin{widetext}
\begin{equation}
\begin{split}
    \frac{\partial^3 V}{\partial x_{mi}\partial x_{nj}\partial x_{pk}}&=\frac{3M\omega_z^2}{L}\sum_{\substack{q=1\\q\neq m}}^N\rho_m\rho_q(\delta_{mn}-\delta_{qn})(\delta_{mp}-\delta_{qp})\\
    &\quad\times\left(\frac{\delta_{ij}U_k^{(mq)}+\delta_{ik}U_j^{(mq)}+\delta_{jk}U_i^{(mq)}}{\left[U^{(mq)}\right]^5}-5\frac{U_i^{(mq)}U_j^{(mq)}U_k^{(mq)}}{\left[U^{(mq)}\right]^7}\right)\,.
\end{split}
\end{equation}
\end{widetext}
With eigenvectors from the aforegoing normal mode analysis we calculate $D_{oqr}$ via (\ref{eq:doqr}) at every sampled $\epsilon$. The permutation symmetry of the resulting tensor serves as a consistency check, and couplings whose magnitude stays below a numerical-zero threshold of $10^{-8}$ for every sampled $\epsilon$ are discarded, which leaves the coupling landscape analyzed in the main text. 

\section{\label{app:res}Finding resonances}
Resonances are identified by two complementary searches, a primary search for exact frequency crossings and a secondary search for near-resonances, both operating on the normal mode spectra sampled as described in Appendix~\ref{app:determination}. For $q\mplus r\Leftrightarrow o$ we calculate the signed detuning defined in Sec.~\ref{sec:theory}, normalized by $\omega_z$,
\begin{equation}
\Delta_{oqr}(\epsilon)\coloneqq\sqrt{\lambda_q}+\sqrt{\lambda_r}-\sqrt{\lambda_o}\,,\label{eq:numeric_detuning}
\end{equation}
at every grid point, for every coupling triple with non-vanishing $D_{oqr}$ and each choice of the sum mode $o$. Triples whose coupling vanishes identically (e.g. by symmetry) are excluded from the search since a frequency match without coupling permits no phonon exchange. Nevertheless we report accidental frequency matches in the tables in the main text (e.g. in Table~\ref{tab:crystal_comparison_two_ions} for $^{9}$Be\textemdash$^{9}$Be). In the primary search, a zero is detected whenever $\Delta_{oqr}$ changes sign between adjacent grid points. The resonance position $\epsilon_\text{Res}$, the coupling $D_{oqr}$, and the mode frequencies are then obtained by linear interpolation onto the crossing, so that $\epsilon_\text{Res}$ is not limited to the grid resolution. No detuning threshold is involved, and every resolved crossing is recorded separately. Couplings with two resonances, as documented in the tables of the main text, are thereby captured without further intervention. Candidates for which the interpolated coupling vanishes at the crossing (below $10^{-8}$) are likewise discarded as accidental. By construction, this search finds every crossing located between two sample points, but it is blind to two cases: zeros without a sign change (tangential touchings) and zeros outside the sampled range. \par
The secondary search addresses detunings that become small without crossing zero. It flags contiguous windows of grid points with
\begin{equation}
    \left|\Delta_{oqr}(\epsilon)\right|<\Delta_\text{thresh}\,,\quad \Delta_\text{thresh}=0.001\,,\label{eq:near_resonance_condition}
\end{equation}
excluding windows that contain a crossing already found by the primary search. For $\omega_z=2\pi\times 1\,$MHz, $\Delta_\text{thresh}=0.001$ corresponds to an absolute detuning of $1\,$kHz in ordinary frequency units. The flagged windows are recorded as near-resonances and classified by their behavior: constant ($\epsilon$-independent detuning), tangential (interior minimum of $|\Delta_{oqr}|$ without a sign change), or edge (window touching a boundary of the sampled range). An example of the constant type is the axial coupling in $^{88}$Sr\textemdash$^{43}$Ca\textemdash$^{43}$Ca discussed in the main text, whose detuning of $8.49\times10^{-5}$ is independent of $\epsilon$ and never crosses zero. A threshold test alone would misreport it as a resonance at every $\epsilon$, whereas the two-stage search correctly classifies it as a near-resonance. In the crystal set studied here, only the constant type occurs at the chosen cutoff. Edge-type windows appear when the cutoff is widened, and correspond to the near-transition crossings treated below. Whether a near-resonance is useful in practice is a separate question, answered by comparing its detuning with the corresponding coupling rate, as exemplified in the main text. \par
Finally, since the sampled range ends at $\epsilon_\text{PT}-10^{-3}$ (Appendix~\ref{app:determination}), a crossing within the last margin below the phase transition escapes both searches. Where the detuning at the end of the range suggests such a crossing, we extend the calculation with additional samples closer to the phase transition (with the same mode tracking) and locate the crossing by the primary method. One second resonance (in $^{40}$Ca\textemdash$^{27}$Al\textemdash$^{27}$Al) was resolved in this way (the detuning changes sign between stable samples, giving $\epsilon_\text{Res}\approx0.5576$, within $10^{-3}$ of $\epsilon_\text{PT}\approx0.5585$).

\section{\label{app:refspecies}The role of the reference species}
The theory in the main text uses a reference species, whose mass $M$ and axial secular frequency $\omega_z$ define a scale for potential energy. Since the values of some quantities explicitly depend on the choice, we always state the reference species used in the calculation. In case a different reference species is used, the following conversion formulas can be used. 
\subsection{Mode frequencies}
The matrix $\mathbb{B}$ and its eigenvalues depend on the relative mass $\mu$, whereas the physical mode frequencies do not depend on the choice of reference species. The mode frequencies are related to the eigenvalues of $\mathbb{B}$ via $\Omega_p^2=\omega_z^2\lambda_p$, where $\omega_z$ is the axial secular frequency of the reference species. Consider the crystal $^{25}$Mg\textemdash$^{27}$Al, for which we use $^{25}$Mg as the reference species in the main text. The relative mass, calculated from the ion masses, is therefore $\mu=1.0799$ (the mass-number ratio $27/25=1.08$ is a convenient approximation). The axial eigenvalues are $\lambda_{[\leftarrow\,\rightarrow ]}=2.89118$ and $\lambda_{[\rightarrow\,\rightarrow]}=0.960889$. With the reference frequency set to $\omega_z=2\pi\times1\,$MHz, the corresponding mode frequencies are $\Omega_{[\leftarrow\,\rightarrow ]}/2\pi=1.700\,$MHz and $\Omega_{[\rightarrow\,\rightarrow]}/2\pi=0.980\,$MHz. If instead we use $^{27}$Al as the reference species, then $\mu'=1/\mu$, and the eigenvalues become $\lambda'_{[\leftarrow\,\rightarrow ]}=\mu\lambda_{[\leftarrow\,\rightarrow ]}=3.12211$ and $\lambda'_{[\rightarrow\,\rightarrow]}=\mu\lambda_{[\rightarrow\,\rightarrow]}=1.03764$. Setting the Al reference frequency to $\omega'_z=2\pi\times1\,$MHz gives mode frequencies $\Omega'_{[\leftarrow\,\rightarrow ]}/2\pi=1.767\,$MHz and $\Omega'_{[\rightarrow\,\rightarrow]}/2\pi=1.019\,$MHz. These differ from the Mg-reference frequencies because fixing the reference frequency to $1\,$MHz for each species implies different trap parameters and hence different traps. In the same physical trap, the Al secular frequency is instead $\omega'_z=\omega_z/\sqrt{\mu}$, and the mode frequencies are unchanged, $\Omega'_p=\omega'_z\sqrt{\lambda'_p}=\omega_z\sqrt{\lambda_p}=\Omega_p$. With the numerical reference frequency held fixed, the mode frequencies instead transform as
\begin{equation}
    \Omega'=\Omega\cdot\mu^{1/2}\,.
\end{equation}

\subsection{Control parameter}
The control parameter $\epsilon$ also depends on $\mu$, and therefore the reference species, similar to the eigenvalues $\lambda$. The parameter $\epsilon$ only acquires concrete meaning when the trap parameters (voltages etc.) are calculated using the parameters (mass, charge, axial secular frequency) for the reference species. Similar to mode frequencies above, the conversion relation is
\begin{equation}
    \epsilon'=\epsilon\cdot\mu^{1/2}\,.
\end{equation}
\subsection{Coupling constants and rates}
Affected is also the third order ion coupling tensor $C_{mnp}$, and, by extension, the third order mode coupling tensor $D_{oqr}$, whose conversion relation is 
\begin{equation}
    D'=D\cdot\mu^{3/2}\,.
\end{equation}
For the basic constant,
\begin{equation}
    \Gamma'_0=\Gamma_0\cdot\mu^{-1/6}\,,
\end{equation}
where $\mu^{-1/6}$ derives from mass replacement $M'=M\mu$, and for the coupling specific constant
\begin{equation}
    \Gamma'_{oqr}=\Gamma_{oqr}\cdot\mu^{3/2}\mu^{-3/4}=\Gamma_{oqr}\cdot\mu^{3/4}\,.
\end{equation}
Overall we have
\begin{equation}
    \Gamma'=\Gamma\cdot\mu^{7/12}\,.
\end{equation}
Note that $\Gamma_0$ contains a factor $\omega_z^{1/6}$, from which a factor $\mu^{-1/12}$ would arise. Moreover, the final rate is multiplied by $\omega_z$, from which one would expect another factor $\mu^{-1/2}$. However, this is not so, because these are just numeric factors that are the same in both calculations (all differences in calculations are found in calculations pertaining to $\mathbb{B}$ (thus $\lambda$) and $C$ (and by extension, $D$), as well as the changed mass, $M$).
\subsection{From diionic to triionic crystals}
The diionic case gives great insights into various formal questions such as the role of relative mass $\mu$. The triionic crystal introduces complexities such as symmetry considerations (in particular ion order). As an example, we consider the eigenvalue of mode $[\leftarrow\,\cdot\,\rightarrow]$ in $[\circ\,\bullet\,\circ]$, in which the central ion does not participate. We would expect that the eigenvalue $\lambda_{[\leftarrow\,\cdot\,\rightarrow]}$ does not depend on $M_\bullet$, and therefore equals the one for the homoionic case, $[\circ\,\circ\,\circ]$, namely $\lambda_{[\leftarrow\,\cdot\,\rightarrow]}=3$. Indeed, we obtain this eigenvalue for both $[\circ\,\bullet\,\circ]$ (e.g. $^{43}$Ca\textemdash$^{88}$Sr\textemdash$^{43}$Ca) and $[\bullet\,\circ\,\bullet]$ (e.g. $^{88}$Sr\textemdash$^{43}$Ca\textemdash$^{88}$Sr), but only {\it if in both cases we take the outer ion as reference}. Only then are all mass properties shifted to the central ion (the (relative) mass of the outer ions is set to $1$, and the central ion acquires a mass $\mu$), where, by the argument just given, it has no effect on this mode. Things are different when the central ion is taken as reference. Then the outer ions acquire a mass $\mu$, and since the outer ions move in $[\leftarrow\,\cdot\,\rightarrow]$, the eigenvalue changes. When for the same crystals we take the central ions as reference, then we find $\lambda_{[\leftarrow\,\cdot\,\rightarrow]}=6.14$ ($=3/\mu$ for $\mu=43/88$) for $^{43}$Ca\textemdash$^{88}$Sr\textemdash$^{43}$Ca and $\lambda_{[\leftarrow\,\cdot\,\rightarrow]}=1.47$ ($=3/\mu$ for $\mu=88/43$) for $^{88}$Sr\textemdash$^{43}$Ca\textemdash$^{88}$Sr.
Once again, the structures of $\mathbb{B}$ and $C_{mnp}$ depend not only on the crystal ordering, but also on the choice of reference species. It is only when the reference frequency $\omega_z$ is taken into account, as discussed above, that choice-dependencies disappear.

\bibliography{apssamp}

@PREAMBLE{
 "\providecommand{\noopsort}[1]{}" 
 # "\providecommand{\singleletter}[1]{#1}%" 
}

@article{Drewsen2015,
	title = {Ion Coulomb crystals},
	volume = {460},
	url = {https://linkinghub.elsevier.com/retrieve/pii/S0921452614008849},
	doi = {10.1016/j.physb.2014.11.050},
	journal = {Physica B: Condensed Matter},
	author = {Drewsen, Michael},
	year = {2015},
	pages = {105--113}
}

@article{Herschbach2012,
	title = {Linear Paul trap design for an optical clock with {Coulomb} crystals},
	volume = {107},
	url = {http://link.springer.com/10.1007/s00340-011-4790-y},
	doi = {10.1007/s00340-011-4790-y},
	journal = {Applied Physics B},
	author = {Herschbach, N. and Pyka, K. and Keller, J. and Mehlstäubler, T. E.},
	year = {2012},
	pages = {891--906}
}

@article{Bruzewicz2019,
	title = {Trapped-ion quantum computing: {Progress} and challenges},
	volume = {6},
	url = {http://aip.scitation.org/doi/10.1063/1.5088164},
	doi = {10.1063/1.5088164},
	journal = {Applied Physics Reviews},
	author = {Bruzewicz, Colin D. and Chiaverini, John and McConnell, Robert and Sage, Jeremy M.},
	year = {2019},
	pages = {021314},
}

@article{Fishman2008,
	title = {Structural phase transitions in low-dimensional ion crystals},
	volume = {77},
	url = {https://link.aps.org/doi/10.1103/PhysRevB.77.064111},
	doi = {10.1103/PhysRevB.77.064111},
	journal = {Physical Review B},
	author = {Fishman, Shmuel and De Chiara, Gabriele and Calarco, Tommaso and Morigi, Giovanna},
	year = {2008},
	pages = {064111}
}

@article{Roos2008,
	title = {Nonlinear coupling of continuous variables at the single quantum level},
	volume = {77},
	doi = {10.1103/PhysRevA.77.040302},
	journal = {Physical Review A},
	author = {Roos, C. F. and Monz, T. and Kim, K. and Riebe, M. and Haeffner, H. and James, D. F. V. and Blatt, R.},
	year = {2008},
	pages = {040302},
}

@article{Nie2009,
	title = {Theory of cross phase modulation for the vibrational modes of trapped ions},
	volume = {373},
	url = {https://linkinghub.elsevier.com/retrieve/pii/S0375960108017106},
	doi = {10.1016/j.physleta.2008.11.045},journal = {Physics Letters A},
	author = {Nie, X. Rebecca and Roos, Christian F. and James, Daniel F.V.},
	year = {2009},
	pages = {422--425},
}

@article{Mcaneny2014,
	title = {Intrinsic anharmonic effects on the phonon frequencies and effective spin-spin interactions in a quantum simulator made from trapped ions in a linear {Paul} trap},
	volume = {90},
	doi = {10.1103/PhysRevA.90.053405},
	journal = {Physical Review A},
	author = {McAneny, M. and Freericks, J. K.},
	year = {2014},
	pages = {053405}
}

@article{Marquet2003,
	title = {Phonon-phonon interactions due to non-linear effects in a linear ion trap},
	volume = {76},
	url = {http://arxiv.org/abs/quant-ph/0211079},
	doi = {10.1007/s00340-003-1097-7},
	journal = {Applied Physics B: Lasers and Optics},
	author = {Marquet, Cyrille and Schmidt-Kaler, Ferdinand and James, Daniel F. V.},
	year = {2003},
	pages = {199--208}
}

@article{Kielpinski2000,
	title = {Sympathetic cooling of trapped ions for quantum logic},
	volume = {61},
	url = {https://link.aps.org/doi/10.1103/PhysRevA.61.032310},
	doi = {10.1103/PhysRevA.61.032310},
	journal = {Physical Review A},
	author = {Kielpinski, D. and King, B. E. and Myatt, C. J. and Sackett, C. A. and Turchette, Q. A. and Itano, W. M. and Monroe, C. and Wineland, D. J. and Zurek, W. H.},
	year = {2000},
	pages = {032310}
}

@article{Wuebbena2012,
	title = {Sympathetic cooling of mixed-species two-ion crystals for precision spectroscopy},
	volume = {85},
	url = {http://link.aps.org/doi/10.1103/PhysRevA.85.043412},
	doi = {10.1103/PhysRevA.85.043412},
	journal = {Physical Review A},
	author = {Wübbena, Jannes B. and Amairi, Sana and Mandel, Olaf and Schmidt, Piet O.},
	year = {2012},
	pages = {043412}
}

@article{Ding2017b,
	title = {Cross-{Kerr} {Nonlinearity} for {Phonon} {Counting}},
	volume = {119},
	url = {https://link.aps.org/doi/10.1103/PhysRevLett.119.193602},
	doi = {10.1103/PhysRevLett.119.193602},
	journal = {Physical Review Letters},
	author = {Ding, Shiqian and Maslennikov, Gleb and Hablützel, Roland and Matsukevich, Dzmitry},
	year = {2017},
	pages = {193602}
}

@article{Ding2018,
	title = {Quantum {Simulation} with a {Trilinear} {Hamiltonian}},
	volume = {121},
	url = {https://link.aps.org/doi/10.1103/PhysRevLett.121.130502},
	doi = {10.1103/PhysRevLett.121.130502},
	journal = {Physical Review Letters},
	author = {Ding, Shiqian and Maslennikov, Gleb and Hablützel, Roland and Matsukevich, Dzmitry},
	year = {2018},
	pages = {130502}
}

@article{Ding2017,
	title = {Quantum {Parametric} {Oscillator} with {Trapped} {Ions}},
	volume = {119},
	url = {https://link.aps.org/doi/10.1103/PhysRevLett.119.150404},
	doi = {10.1103/PhysRevLett.119.150404},
	journal = {Physical Review Letters},
	author = {Ding, Shiqian and Maslennikov, Gleb and Hablützel, Roland and Loh, Huanqian and Matsukevich, Dzmitry},
	year = {2017},
	pages = {150404}
}

@article{Maslennikov2019,
	title = {Quantum absorption refrigerator with trapped ions},
	volume = {10},
	url = {http://www.nature.com/articles/s41467-018-08090-0},
	doi = {10.1038/s41467-018-08090-0},
	journal = {Nature Communications},
	author = {Maslennikov, Gleb and Ding, Shiqian and Hablützel, Roland and Gan, Jaren and Roulet, Alexandre and Nimmrichter, Stefan and Dai, Jibo and Scarani, Valerio and Matsukevich, Dzmitry},
	year = {2019},
	pages = {202}
}

@article{James1998,
	title = {Quantum dynamics of cold trapped ions with application to quantum computation},
	volume = {66},
	url = {http://link.springer.com/10.1007/s003400050373},
	doi = {10.1007/s003400050373},
	journal = {Applied Physics B: Lasers and Optics},
	author = {James, D.F.V.},
	year = {1998},
	pages = {181--190}
}

@article{Morigi2001,
	title = {Two-species {Coulomb} chains for quantum information},
	volume = {13},
	url = {http://link.springer.com/10.1007/s100530170275},
	doi = {10.1007/s100530170275},
	journal = {The European Physical Journal D},
	author = {Morigi, G. and Walther, H.},
	year = {2001},
	pages = {261--269}
}

@article{Dawel2026,
  title = {High-stability optical clock based on a continuously ground-state cooled ${\mathrm{Al}}^{+}$ ion without compromising its accuracy},
  author = {Dawel, Fabian and Pelzer, Lennart and Dietze, Kai and Kramer, Johannes and Hild, Marek and King, Steven A. and Spethmann, Nicolas C. H. and Klose, Joshua and Stahl, Kilian and D\"orscher, S\"oren and Benkler, Erik and Lisdat, Christian and Porsev, Sergey G. and Safronova, Marianna S. and Schmidt, Piet O.},
  journal = {Phys. Rev. Res.},
  volume = {8},
  pages = {023327},
  year = {2026},
  doi = {10.1103/48zr-2t1p},
  url = {https://link.aps.org/doi/10.1103/48zr-2t1p}
}

@article{Fabrikant2024,
  title = {Cooling Trapped Ions with Phonon Rapid Adiabatic Passage},
  author = {Fabrikant, M. I. and Lauria, P. and Madjarov, I. S. and Burton, W. C. and Sutherland, R. T.},
  journal = {Phys. Rev. X},
  volume = {14},
  pages = {041046},
  year = {2024},
  doi = {10.1103/PhysRevX.14.041046},
  url = {https://link.aps.org/doi/10.1103/PhysRevX.14.041046}
}

@article{Hou2024,
  title = {Indirect Cooling of Weakly Coupled Trapped-Ion Mechanical Oscillators},
  author = {Hou, Pan-Yu and Wu, Jenny J. and Erickson, Stephen D. and Zarantonello, Giorgio and Brandt, Adam D. and Cole, Daniel C. and Wilson, Andrew C. and Slichter, Daniel H. and Leibfried, Dietrich},
  journal = {Phys. Rev. X},
  volume = {14},
  pages = {021003},
  year = {2024},
  doi = {10.1103/PhysRevX.14.021003},
  url = {https://link.aps.org/doi/10.1103/PhysRevX.14.021003}
}

@article{Sorensen1999,
  title = {Quantum Computation with Ions in Thermal Motion},
  author = {S\o{}rensen, Anders and M\o{}lmer, Klaus},
  journal = {Phys. Rev. Lett.},
  volume = {82},
  pages = {1971--1974},
  year = {1999},
  doi = {10.1103/PhysRevLett.82.1971},
  url = {https://link.aps.org/doi/10.1103/PhysRevLett.82.1971}
}

@article{Zarantello2019,
  title = {Robust and Resource-Efficient Microwave Near-Field Entangling $^{9}{\mathrm{Be}}^{+}$ Gate},
  author = {Zarantonello, G. and Hahn, H. and Morgner, J. and Schulte, M. and Bautista-Salvador, A. and Werner, R. F. and Hammerer, K. and Ospelkaus, C.},
  journal = {Phys. Rev. Lett.},
  volume = {123},
  pages = {260503},
  year = {2019},
  doi = {10.1103/PhysRevLett.123.260503},
  url = {https://link.aps.org/doi/10.1103/PhysRevLett.123.260503}
}

@misc{JohnsonRuzic2025,
  title = {Nonlinear Coupling between Motional Modes in Trapped Ion Quantum Processors},
  author = {Johnson, Wes and Ruzic, Brandon},
  year = {2025},
  eprint = {2510.07590},
  archivePrefix = {arXiv},
  primaryClass = {quant-ph},
  note = {Revised June 2026}
}

\end{document}